\documentclass[12pt]{iopjournal}
\newif\ifpreprint
\preprinttrue % Use \preprintfalse to restore the Journal of Physics A heading.
\usepackage[T1]{fontenc}
\usepackage{lmodern}
\usepackage{amsmath,amssymb,mathtools,bm}
\usepackage{booktabs,array,placeins}
\usepackage{cite}
\usepackage{microtype}
\usepackage{ragged2e}
\AtBeginDocument{\justifying} % Override the class's flush-left body text.
\hypersetup{
    hidelinks,
    pdftitle={Superoscillations beyond bandlimited spectra: a weight-based definition},
    pdfauthor={Lorenzo Marrucci}
}
\fancyhfoffset{0pt}
\ifpreprint
    \renewcommand{\headrulewidth}{0pt}
    \renewcommand{\footrulewidth}{0pt}
    \renewcommand{\articletype}[1]{}
\else
    \newcommand{\journalname}{Journal of Physics A: Mathematical and Theoretical}
    \renewcommand{\articletype}[1]{%
        {\vspace*{-8mm}\noindent\Large\sffamily\journalname\par}%
        \vspace{8mm}\noindent{\scriptsize\sffamily\bfseries\MakeUppercase{#1}}\par
        \vspace{2mm}%
    }
\fi
\DeclareMathOperator{\sech}{sech}
\DeclareMathOperator{\erfc}{erfc}
\allowdisplaybreaks

\begin{document}
\articletype{Paper}

\title{Superoscillations beyond bandlimited spectra: a weight-based definition}

\author{Lorenzo Marrucci$^{1}$}

\affil{$^1$Department of Physics ``Ettore Pancini'', Universit{\`a} di Napoli Federico II, Naples, Italy}

\email{lorenzo.marrucci@unina.it}

\keywords{superoscillations, unbounded spectra, Fourier analysis, optical vortices, weak values}

\begin{abstract}
    \justifying
    The standard definition of superoscillations applies only to functions with bounded spectral support, a restriction that can be too stringent for most physical applications. Here, I introduce a quantum-inspired definition of superoscillations, termed $W$-superoscillations, that applies to square-integrable functions with bounded or unbounded spectral support. A function is $W$-superoscillatory if a spatial mask selecting a fraction $W$ of the squared $L^2$ norm yields a mean frequency above the upper-tail mean of the original spectrum at the same weight. I illustrate this definition through examples including variants of the prototypical one-dimensional binomial superoscillatory function and two-dimensional vortex functions. In one dimension, I also prove that any $W$-superoscillatory function admits a bandlimited approximation with relative $L^2$ error below $\sqrt{W}$. The approximant can be chosen to match the function and its derivative and to be conventionally superoscillatory at any prescribed point within the mask where the local frequency exceeds the upper-tail mean. Finally, I relate $W$-superoscillations to frequency weak values obtained through postselection over an extended spatial region.
\end{abstract}

\section{Introduction}

Superoscillations occur when a signal or wave oscillates locally faster than the highest frequency present in its Fourier spectrum \cite{berry_faster_1994,kempf_black_2000}. A prototypical example was proposed by Aharonov, Popescu, and Rohrlich (APR) in 1991 \cite{aharonov_soft_1991}: a wave whose spectrum is confined to frequencies between $-\omega_B$ and $\omega_B$ can oscillate within a limited spatiotemporal region approximately like a pure harmonic signal with frequency $\omega_S \gg \omega_B$. Superoscillations have attracted considerable attention in optics and other areas of physics and engineering \cite{berry_evolution_2006,ferreira_nyquist_2006,berry_roadmap_2019,chen_superoscillation_2019,zheludev_optical_2022,jordan_superoscillations_2025}. The phenomenon has been demonstrated experimentally in both classical and quantum regimes \cite{huang_optical_2007,rogers_lens_2012,yuan_quantum_2016,ghosh_azimuthal_2023,ma_observation_2026}.

The standard definition of superoscillations applies only to functions with a strictly bounded Fourier spectrum. However, this is rarely the case for physically relevant functions \cite{berry_superoscillations_2019}. Such functions may have an approximately bounded Fourier spectrum, with most of their spectral weight confined to a finite range of frequencies, while weak spectral tails often extend indefinitely. In practice, the spectral boundaries may not even be physically well defined, since weak spectral components can fall below the noise level or the sensitivity threshold of a measurement. In such cases, the standard definition of superoscillations may fail or be practically untestable. Yet, the physical properties and potential applications associated with superoscillations are usually not significantly affected by the precise form of the spectral tails \cite{berry_superoscillations_2019}, so it should still be possible to formulate a suitable notion of superoscillations in these cases. For example, in Berry's words, ``it is nevertheless reasonable to use the term `superoscillations' to describe fast oscillations, if there are similar genuinely out-of-spectrum oscillations of an associated band-limited function that closely approximates the physics'' \cite{berry_superoscillations_2019}. Berry and Shukla \cite{berry_semiclassical_2021} introduced the related concept of ``semiclassical superoscillations'', which also applies to unbounded spectra and describes oscillations in which a wave function has a local momentum exceeding the values allowed by classical physics. Although it does not require bounded spectra, this alternative definition relies on an underlying wave equation (e.g., the Helmholtz or Schrödinger equation) to provide a local classical momentum benchmark and has no clear relationship with the function's overall spectrum.

Here, I propose a generalization of the concept of superoscillations, termed $W$-superoscillations, that applies to functions with bounded or unbounded spectra while remaining close in spirit to the standard definition. This proposal is inspired by my recent work on the possible violation of conservation laws by superoscillating wavefunctions, which calls for experimentally viable operational definitions of local frequency and the relevant spectral bounds \cite{cameron_evidence_2026}. The new definition requires only that the functions belong to a normed space, as is generally the case for physically relevant functions. Here, I focus on square-integrable functions in $L^2$, for which the squared norm is related to the energy or power of the signal, or to the total detection probability in the quantum case.\footnote{For idealized waveforms that are not square-integrable, this requirement can often be met by suitable windowing~\cite{berry_uncertainty_2022,berry_escaping_2018} or, in the periodic case, by considering a single period, as illustrated in Sections~\ref{sec:whole-line-binomial} and~\ref{sec:periodic-binomial}, respectively.} The core idea is to introduce a ``weight'' $W \in \lbrack 0,1\rbrack$, defined as a prescribed fraction of the squared norm of the function in either the spatial or the frequency domain. If a suitable spatial sampling with weight $W$ yields an average local frequency greater than the maximal mean frequency obtainable by selecting the same weight $W$ from the Fourier spectrum, the function is said to be $W$-superoscillating. For nonzero $W$, this criterion can also be satisfied by functions with unbounded spectra. Moreover, it can be relatively insensitive to weak residual spectral tails with weight $\ll W$.

Section~\ref{sec:criterion} introduces the proposed definition and derives a sufficient condition for ruling out $W$-superoscillations. Sections~\ref{sec:binomial}--\ref{sec:bounded-pedestal} illustrate its main features through examples. Section~\ref{sec:bandlimited-approximation} shows that in one dimension a $W$-superoscillating function can be approximated by a bandlimited function that is superoscillatory in the standard sense at a point where the two local frequencies agree. This point may be prescribed within the mask if the original local frequency there exceeds the upper-tail mean at weight $W$. Finally, Section~\ref{sec:weak-values} discusses the connection between the proposed definition and weak values.

\section{Criterion for W-superoscillations}
\label{sec:criterion}
Consider a square-integrable, complex-valued function $f(x)$ of a single real spatial variable $x$; the extension to higher dimensions is discussed below. The Fourier transform convention is
\begin{equation}
    F(\omega) = \int_{- \infty}^{+ \infty}{f(x)e^{- i\omega x}\, dx}.
\end{equation}
Here, $\omega$ is an angular spatial frequency, and the transform is understood in the $L^{2}$ sense. To ensure that the frequency averages introduced below are finite, I shall assume throughout that $f \in H^{1}\left( \mathbb{R} \right)$, meaning that both $f$ and its first weak derivative $f'$ are square-integrable. The squared $L^2$ norm of $f$ is
\begin{equation}
    N = \int_{- \infty}^{+ \infty}{\left| f(x) \right|^{2}\, dx} = \frac{1}{2\pi}\int_{- \infty}^{+ \infty}{\left| F(\omega) \right|^{2}\, d\omega}.
\end{equation}
The corresponding normalized densities in the spatial and frequency domains are
\begin{equation}
    \rho(x) = \frac{\left| f(x) \right|^{2}}{N},\quad\quad p(\omega) = \frac{\left| F(\omega) \right|^{2}}{2\pi N}.
\end{equation}
These may be probability densities in quantum mechanics or normalized intensity, power, or energy densities for classical waves.

To probe a specific spatial region of the function, let us introduce a real, nonnegative spatial ``mask'' $m(x)$, with $0 \leq m(x) \leq 1$, and denote its Fourier transform by $M(\omega)$. A mask is said to be admissible if the masked function $mf$ also belongs to $H^{1}\left( \mathbb{R} \right)$.
The ``masked function'' is defined as $f_{m}(x) = m(x)f(x)$. It contains information about $f(x)$ within the spatial region where the mask is appreciably nonzero. Its Fourier spectrum is
\begin{equation}
    F_{m}(\omega) = \int_{- \infty}^{+ \infty}{m(x)f(x)e^{- i\omega x}dx} = \frac{1}{2\pi}(M*F)(\omega),
\end{equation}
where $*$ denotes ordinary convolution and the second equality holds for square-integrable masks. The fraction of the squared norm transmitted by the mask, or ``weight'', is
\begin{equation}
    W = \frac{1}{N}\int_{- \infty}^{+ \infty}{m^{2}(x)\left| f(x) \right|^{2}dx} = \frac{1}{2\pi N}\int_{- \infty}^{+ \infty}{\left| F_{m}(\omega) \right|^{2}d\omega}.
\end{equation}
For a nontrivial selection, $0 < W < 1$. The mean frequency of the masked function is then
\begin{equation}
    \langle\omega\rangle_{m} = \frac{1}{2\pi NW}\int_{- \infty}^{+ \infty}{\omega\left| F_{m}(\omega) \right|^{2}\, d\omega}.
\end{equation}
By Plancherel's theorem and the fact that the mask is real-valued, the following identities hold:
\begin{equation}
    \langle\omega\rangle_{m} = \frac{1}{NW}\int_{- \infty}^{+ \infty}{m(x)^{2}\operatorname{Im}\left\lbrack f^{*}(x)f'(x) \right\rbrack\, dx} = \frac{1}{W}{\int_{- \infty}^{+ \infty}{m(x)^{2}\rho(x)\omega_{\mathrm{loc}}(x)\, dx}},
    \label{eq_omegam_vs_omegaloc}
\end{equation}
where the second equality introduces the local frequency
\begin{equation}
    \omega_{\mathrm{loc}}(x) = \operatorname{Im}\left\lbrack f^{*}(x)f'(x) \right\rbrack/\left| f(x) \right|^{2}=\operatorname{Im}\lbrack f'(x)/f(x)\rbrack.
\end{equation}
Thus, the mean frequency of the transmitted wave is a weighted spatial average of the local frequency (or phase gradient) over the region selected by the mask. The mask introduces no additional phase gradient, although it generally broadens the spectrum. The first expression in (\ref{eq_omegam_vs_omegaloc}) avoids division by zero at nodes.

Let us now select the highest frequencies in the spectrum of $f$ carrying the same total weight $W$ as the selection made by the mask. To do so, choose a threshold $\omega_{W}$ such that
\begin{equation}
    \int_{\omega_{W}}^{+ \infty}{p(\omega)\, d\omega} = W.
\end{equation}
Such a threshold exists because $p$ is an integrable density. If the spectrum has a gap, the threshold need not be unique, but the selected spectral tail and its mean frequency are independent of this choice. The mean frequency of this upper spectral tail of weight $W$ is defined as
\begin{equation}
    \bar{\omega}(W) = \frac{1}{W}\int_{\omega_{W}}^{+ \infty}{\omega p(\omega)\, d\omega}.
\end{equation}

This upper-tail mean is also the largest mean frequency obtainable from a selection of the original spectrum with weight $W$. More precisely, any spectral transmission function $0 \leq a(\omega) \leq 1$ satisfying $\int a(\omega)p(\omega)\, d\omega = W$ obeys
\begin{equation}
    \frac{1}{W}\int_{- \infty}^{+ \infty}{\omega a(\omega)p(\omega)\, d\omega} \leq \bar{\omega}(W).
\end{equation}
To see this, set $a_{*}(\omega) = \mathbf{1}_{\{\omega > \omega_{W}\}}$. The product $\left( \omega - \omega_{W} \right)\left\lbrack a_{*}(\omega) - a(\omega) \right\rbrack$ is everywhere nonnegative. Integrating this product against $p$ and using the fact that both selections have the same weight yields the stated inequality.

\textbf{Definition.} A function $f(x)$ is said to be $W$-superoscillatory if there exists an admissible mask $m(x)$ selecting a nonzero weight $W$ of the function such that
\begin{equation}
    \boxed{\langle\omega\rangle_{m} > \bar{\omega}\left( W \right).}
    \label{eq_Wsuperoscillation_criterion}
\end{equation}
In other words, for a given real amplitude mask selecting a fraction $W$ of the squared norm, the criterion tests whether the mean local frequency $\langle\omega\rangle_{m}$ sampled by the mask exceeds the largest mean frequency $\bar{\omega}(W)$ obtainable by selecting the same weight $W$ from the original spectrum. The local quantity being averaged remains the phase gradient $\omega_{\mathrm{loc}}$, as in conventional superoscillations. The main departure from the conventional definition lies in the spectral benchmark: at finite $W$, the benchmark is an upper-tail mean rather than the exact upper edge of the spectrum. For $f \in H^{1}\left( \mathbb{R} \right)$, this upper-tail mean is always finite. The criterion therefore applies to both bounded and unbounded spectra; whether it is satisfied depends on the function, the mask, and the corresponding weight $W$.

As $W\to0$, $\bar\omega(W)$ tends to the essential upper spectral edge, possibly $+\infty$. For masks supported in shrinking neighborhoods of a fixed point where $f$ is nonzero and $\omega_{\mathrm{loc}}$ is continuous, the masked mean tends to the local frequency there. Hence, in this limit the $W$-superoscillations criterion becomes equivalent to the standard one. For an unbounded spectrum, it always fails. However, functions with unbounded spectra may still satisfy the $W$-superoscillation criterion, even in the limit $W\to0$, if the mask center is allowed to vary while taking the limit, as illustrated in Sec.~\ref{sec:vortex}.

Several points about the scope of the proposed definition merit discussion. First, although the $W$-superoscillation criterion was formulated in terms of the upper spectral tail, it also detects superoscillations associated with the lower tail. To see this, let us introduce the lower-tail mean frequency as
\begin{equation}
    \bar{\omega}_-(W) = \frac{1}{W}\int_{-\infty}^{\omega_{1-W}}{\omega p(\omega)\, d\omega}.
\end{equation}
The corresponding criterion for weighted superoscillations in the negative frequency direction would be $\langle\omega\rangle_{m} < \bar{\omega}_-\left( W \right)$ for a suitable mask $m(x)$ and weight $W$. This inequality is equivalent to (\ref{eq_Wsuperoscillation_criterion}) under the substitutions $m(x)\rightarrow m_c(x)=\sqrt{1-m^2(x)}$ and $W\rightarrow 1-W$ (provided that $m_c$ is also admissible). The equivalence follows from the identity
\begin{equation}
W\langle \omega \rangle_m +(1-W)\langle \omega \rangle_{m_c} = W\bar{\omega}(W) + (1-W)\bar{\omega}_-(1-W)=\langle \omega \rangle,
\label{eq:complementarymask}
\end{equation}
where $\langle \omega \rangle=\int_{-\infty}^{+\infty}\omega p(\omega)d\omega$. Typically, a small superoscillating region with a high local frequency $\omega_{\mathrm{loc}}$ satisfies (\ref{eq_Wsuperoscillation_criterion}) for small $W$. A superoscillating region with a low local frequency $\omega_{\mathrm{loc}}$ is detected by the same criterion with $W$ close to 1 (so that $1-W$ is small), using a mask that excludes the region and whose complement $m_c(x)$ therefore selects it.

Second, for a bounded spectrum with upper edge $\omega_{B}$, the upper-tail mean satisfies $\bar{\omega}(W) \leq \omega_{B}$, with $\bar{\omega}(W) \to \omega_{B}$ as $W \to 0$, where $\omega_{B}$ denotes the essential upper edge. Any masked mean $\langle\omega\rangle_{m}>\omega_{B}$ therefore satisfies the proposed inequality, so standard bounded-spectrum superoscillations are also $W$-superoscillatory. At finite weight $W$, however, the criterion requires only that the masked mean exceed the upper-tail mean, which may lie below the edge. For example, Sec.~\ref{sec:bounded-pedestal} constructs an explicit bounded-spectrum function that is $W$-superoscillatory even though its local phase gradient nowhere exceeds the full band edge. The two definitions are therefore not fully equivalent, even for bounded spectra. The contribution of a weak upper tail depends on both the fraction of $W$ it carries and the frequencies it contains; the tail is not discarded outright. The example in Sec.~\ref{sec:bounded-pedestal} illustrates how the new criterion can preserve a physically meaningful classification when a very weak spectral pedestal changes the exact band edge without changing the local phase gradient.

Third, like the standard definition, the new criterion does not detect superoscillations of a purely real standing wave: for real masks, both the numerator of the local phase gradient and the masked mean frequency vanish, whereas the upper-tail mean is nonnegative. Covering this case would require a criterion based on a different measure of local oscillation, for example one obtained by adapting the ideas proposed in \cite{berry_superoscillations_2020} or \cite{li_proposal_2024}.

Finally, in more than one spatial dimension, the same construction can be applied along any chosen unit direction $\mathbf{n}$ by considering the scalar component $\mathbf{n} \cdot \boldsymbol{\omega}$. The upper spectral tail then corresponds to a half-space, and the masked mean is the mean of the same component. This provides a precise directional extension without requiring an arbitrary ordering of vectors. An example is presented in Sec.~\ref{sec:vortex}.

\subsection{A sufficient condition for ruling out W-superoscillations}
\label{sec:Wsuperoscillation-exclusion}
A single admissible mask satisfying Eq.~\eqref{eq_Wsuperoscillation_criterion} establishes that a function is $W$-superoscillatory. Ruling out $W$-superoscillations requires showing that the inequality fails for every admissible mask. The following sufficient condition reduces this check to a single spectral comparison.

Assume that $v_-\leq\omega_{\mathrm{loc}}(x)\leq v_+$ almost everywhere with respect to $\rho(x)\,dx$ and that the global mean frequency satisfies
\begin{equation}
    \langle\omega\rangle
       =\int_{\mathbb R}\omega p(\omega)\,d\omega=\int_{\mathbb R}\rho(x)\omega_{\mathrm{loc}}(x)\,dx,
    \qquad v_-<\langle\omega\rangle<v_+.
\end{equation}
For any real-valued amplitude mask $0\leq m\leq1$ with weight $W$, the transmitted current satisfies
\begin{equation}
    W\langle\omega\rangle_m
       \leq\min\left\{v_+W,\ \langle\omega\rangle-v_-(1-W)\right\}.
    \label{eq:all-mask-current-bound}
\end{equation}
The first bound follows by integrating $\omega_{\mathrm{loc}}\leq v_+$ against $m^2\rho$. For the second bound, the complementary density $(1-m^2)\rho$ integrates to $1-W$, so its contribution to the global mean frequency is at least $v_-(1-W)$.

Define $H(W)=W\bar\omega(W)$ as the first moment of the upper spectral tail. Writing $H(W)=\int_0^W\omega_u\,du$ shows that $H$ is concave because the upper-tail threshold $\omega_u$ is nonincreasing in $u$. The endpoint values are $H(0)=0$ and $H(1)=\langle\omega\rangle$. Set
\begin{equation}
    W_* = \frac{\langle\omega\rangle-v_-}{v_+-v_-}.
\end{equation}
The two bounds in Eq.~\eqref{eq:all-mask-current-bound} meet at $W_*$. The first equals $H(0)$ at $W=0$, and the second equals $H(1)$ at $W=1$. If $H(W_*)\geq v_+W_*$, concavity guarantees that $H$ is at least as large as the first bound for $W\leq W_*$ and the second for $W\geq W_*$. Consequently,
\begin{equation}
    \boxed{\begin{gathered}\bar\omega(W_*)\geq v_+
       \quad\Longrightarrow\quad
       \langle\omega\rangle_m\leq\bar\omega(W),\\
       \text{for every admissible }m\text{ and every }0<W<1.
       \end{gathered}}
    \label{eq:all-mask-tail-certificate}
\end{equation}
The weight $W_*$ specifies where to make the spectral comparison. If the sufficient condition fails, the existence of an admissible mask satisfying Eq.~\eqref{eq_Wsuperoscillation_criterion} remains open. In higher dimensions, the same argument applies along a given direction using the directional local frequency and the corresponding spectral marginal.

\FloatBarrier
\section{Examples with prototypical binomial-function superoscillations}
\label{sec:binomial}
This section illustrates the application of the criterion for $W$-superoscillations using unbounded-spectrum variants of the familiar binomial superoscillatory function.

\subsection{Constructing a square-integrable example on the whole line}
\label{sec:whole-line-binomial}
\begin{figure}[!htbp]
\centering
\includegraphics[width=0.48\textwidth]{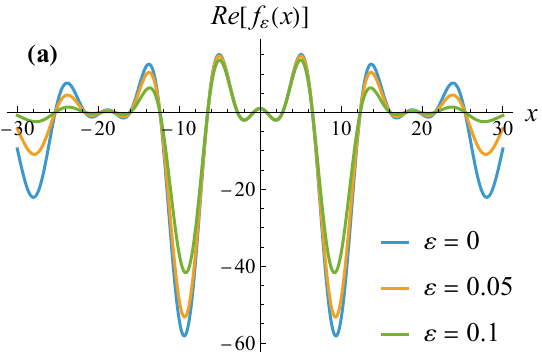}
\hfill
\includegraphics[width=0.48\textwidth]{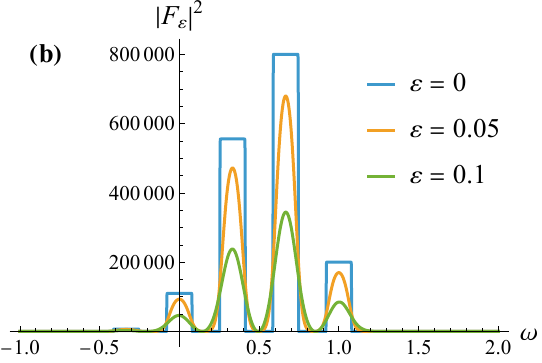}
\caption{\textbf{The localized binomial function and its power spectrum.} Panel (a): real part of $f_\varepsilon(x)$ for $n=6$, $\alpha=2$, $\delta=0.08$ and three values of $\varepsilon$. Panel (b): corresponding power spectrum $|F_\varepsilon(\omega)|^2$.}
\label{fig:f_eps}
\end{figure}

Let $n \geq 1$ be an integer and $\alpha > 1$. The classic binomial superoscillatory function is
\begin{equation}
    b_{n}(x) = \left\lbrack \cos(x/n) + i\alpha\sin(x/n) \right\rbrack^{n} = \sum_{j = 0}^{n}{c_{j}e^{i\omega_{j}x}},
\end{equation}
with
\begin{equation}
    \omega_{j} = 1 - \frac{2j}{n},\quad\quad c_{j} = \binom{n}{j}\left( \frac{1 + \alpha}{2} \right)^{n - j}\left( \frac{1 - \alpha}{2} \right)^{j}.
\end{equation}
Its phase gradient at the origin is $\alpha > 1$, although the frequency of every Fourier component lies in $\lbrack - 1,1\rbrack$. Thus $b_n(x)$ is superoscillatory according to the standard criterion. Since it is periodic, it is not square-integrable on $\mathbb{R}$. A bandlimited function in $L^{2}\left( \mathbb{R} \right)$ can be obtained by multiplying it by a localization envelope. Choose $0 < \delta < 1/n$ and introduce the sinc envelope
\begin{equation}
    h_{\delta,0}(x) = \frac{\sin(\delta x)}{\delta x}.
\end{equation}
The resulting square-integrable function is (see Fig.~\ref{fig:f_eps}a for $\varepsilon=0$)
\begin{equation}
    f_{0}(x) = h_{\delta,0}(x)b_{n}(x).
    \label{eq:f0}
\end{equation}
Its Fourier transform is
\begin{equation}
    F_{0}(\omega) = \frac{\pi}{\delta}\sum_{j = 0}^{n}c_{j}\,\mathbf{1}_{\{\left| \omega - \omega_{j} \right| < \delta\}}.
\end{equation}

The discrete spectral lines have become disjoint rectangular packets, each of half-width $\delta$ (Fig.~\ref{fig:f_eps}b for $\varepsilon=0$). Thus $f_{0} \in H^{1}\left( \mathbb{R} \right)$, and its upper spectral edge is $\omega_{B} = 1 + \delta$, rather than $1$. Taking $\alpha > 1 + \delta$ ensures that the phase gradient at the origin, which is unaffected by the real-valued envelope, exceeds this edge. Since the rectangular packets are disjoint, the squared norm is given exactly by
\begin{equation}
    N_{0} = \frac{\pi}{\delta}\sum_{j = 0}^{n}c_{j}^{2}.
\end{equation}

Unbounded spectral tails can be introduced by replacing each rectangular spectral packet with
\begin{equation}
    B_{\delta,\varepsilon}(u) = \frac{1}{2}\left\lbrack \tanh\left( \frac{u + \delta}{\varepsilon} \right) - \tanh\left( \frac{u - \delta}{\varepsilon} \right) \right\rbrack,
\end{equation}
where $\varepsilon > 0$, and defining the modified spectrum by
\begin{equation}
    F_{\varepsilon}(\omega) = \frac{\pi}{\delta}\sum_{j = 0}^{n}c_{j}B_{\delta,\varepsilon}\left( \omega - \omega_{j} \right).
\end{equation}
This smooths both edges of each rectangular packet, introducing unbounded spectral tails, as shown in Fig.~\ref{fig:f_eps}b for $\varepsilon>0$. The original square-integrable function with bounded spectral support is recovered as $\varepsilon \to 0^{+}$.

The inverse Fourier transform $f_{\varepsilon}(x)$ of $F_{\varepsilon}(\omega)$ can be obtained in closed form. To this end, introduce the normalized smoothing kernel
\begin{equation}
    K_{\varepsilon}(u) = \frac{1}{2\varepsilon}\sech^{2}(u/\varepsilon) = \frac{d}{du}\left\lbrack \frac{1}{2}\tanh\left( \frac{u}{\varepsilon} \right) \right\rbrack.
\end{equation}
This gives
\begin{equation}
    B_{\delta,\varepsilon} = \mathbf{1}_{\lbrack - \delta,\delta\rbrack}*K_{\varepsilon}\ ,
\end{equation}
so that
\begin{equation}
    F_{\varepsilon} = F_{0}*K_{\varepsilon} .
\end{equation}
The inverse Fourier transform of the kernel $K_{\varepsilon}$ is
\begin{equation}
    k_{\varepsilon}(x) = \frac{1}{2\pi}\int_{- \infty}^{+ \infty}{K_{\varepsilon}(u)e^{iux}du} = \left( \frac{1}{2\pi} \right)\frac{\pi\varepsilon x/2}{\sinh\left(\pi\varepsilon x/2 \right)}.
\label{eq:kepsilon}
\end{equation}
The convolution theorem therefore gives
\begin{equation}
    f_{\varepsilon}(x) = 2\pi k_{\varepsilon}(x)f_{0}(x) = 2\pi k_{\varepsilon}(x)h_{\delta,0}(x)b_{n}(x) = h_{\delta,\varepsilon}(x)b_{n}(x),
\end{equation}
where the final expression introduces the combined envelope
\begin{equation}
    h_{\delta,\varepsilon}(x) = 2\pi k_{\varepsilon}(x)h_{\delta,0}(x) = \frac{\sin(\delta x)}{\delta x}\frac{\pi\varepsilon x/2}{\sinh(\pi\varepsilon x/2)}.
\end{equation}
Both ratios appearing in $h_{\delta,\varepsilon}(x)$ extend continuously to the value $1$ at the origin, so that $h_{\delta,\varepsilon}(0) = 1$. Thus, the function $f_{\varepsilon}$ depends only weakly on $\delta$ and $\varepsilon$ in a sufficiently small neighborhood of $x = 0$. For every $\varepsilon > 0$, the envelope decays exponentially for large $|x|$, and $f_{\varepsilon} \in H^{1}\left( \mathbb{R} \right)$. Its spectrum has exponentially decaying tails rather than a finite edge. In particular, at large positive frequencies, its amplitude behaves as
\begin{equation}
    F_{\varepsilon}(\omega) \sim A_{\varepsilon}e^{- 2\omega/\varepsilon}\quad(\omega \rightarrow + \infty),
\end{equation}
with
\begin{equation}
    A_{\varepsilon} = \frac{2\pi}{\delta}\sinh(2\delta/\varepsilon)\left\lbrack \cosh\left( \frac{2}{n\varepsilon} \right) + \alpha\sinh\left( \frac{2}{n\varepsilon} \right) \right\rbrack^{n} > 0.
\end{equation}

\begin{figure}[!htbp]
\centering
\includegraphics[width=0.48\textwidth]{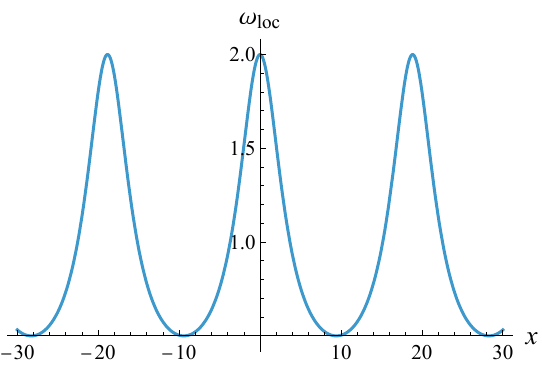}
\caption{\textbf{A common phase gradient for the binomial family.} Local frequency $\omega_{\mathrm{loc}}(x)$ for $n=6$ and $\alpha=2$.}
\label{fig:omegalocFig}
\end{figure}

The additional smoothing factor $2\pi k_{\varepsilon}(x)$ is real and strictly positive, so the combined envelope $h_{\delta,\varepsilon}(x)$ retains the sign changes of the sinc factor. Consequently, away from the zeros of $h_{\delta,0}(x)$, all the functions $f_{\varepsilon}(x)$ share the same phase gradient, independent of $\delta$ and $\varepsilon$, given by
\begin{equation}
    \omega_{\mathrm{loc}}(x) = \frac{\alpha}{D(x)} \qquad \text{with} \qquad D(x)= \cos^{2}(x/n) + \alpha^{2}\sin^{2}(x/n)
\end{equation}
(see Fig.~\ref{fig:omegalocFig}). In particular, $\omega_{\mathrm{loc}}(0) = \alpha$. At the zeros of $h_{\delta,0}$, the current numerator $\operatorname{Im}\left( f^{*}f' \right)$ remains well defined and is the appropriate quantity to integrate.

\subsection{Verifying the criterion for W-superoscillations}
\label{sec:verifyingWsuperoscillation}
Consider the real-valued Gaussian mask
\begin{equation}
    m_{\sigma}(x) = e^{- x^{2}/\left( 2\sigma^{2} \right)},\quad\quad\sigma > 0.
\end{equation}
This mask belongs to $H^{1}\left( \mathbb{R} \right)$, satisfies $0 < m_{\sigma} \leq 1$, and has a spectrum centered at zero frequency. Using $|b_n(x)|^2=D^n(x)$, define the two spatial integrals
\begin{equation}
    I_{\varepsilon}(\sigma) = \int_{- \infty}^{\infty}{m_{\sigma}^{2}(x)\left| f_{\varepsilon}(x) \right|^{2}\, dx} = \int_{- \infty}^{\infty}{e^{- x^{2}/\sigma^{2}}h_{\delta,\varepsilon}^{2}(x)D^{n}(x)\, dx},
\end{equation}
\begin{equation}
    J_{\varepsilon}(\sigma) = \int_{- \infty}^{\infty}{m_{\sigma}^{2}(x)\omega_{\mathrm{loc}}(x)\left| f_{\varepsilon}(x) \right|^{2}\, dx} = \alpha\int_{- \infty}^{\infty}{e^{- x^{2}/\sigma^{2}}h_{\delta,\varepsilon}^{2}(x)D^{n - 1}(x)\, dx}.
\end{equation}
The squared norm, transmitted weight, and masked mean frequency are then
\begin{equation}
    N_{\varepsilon} = \int_{- \infty}^{\infty}{\left| f_{\varepsilon}(x) \right|^{2}\, dx} = \frac{1}{2\pi}\int_{- \infty}^{\infty}\left| F_{\varepsilon}(\omega) \right|^{2}\, d\omega,\quad\quad W = \frac{I_{\varepsilon}}{N_{\varepsilon}},\quad\quad\langle\omega\rangle_{m} = \frac{J_{\varepsilon}}{I_{\varepsilon}}.
\end{equation}
To determine the upper-tail threshold, solve the following scalar equation for $\omega_{W}$:
\begin{equation}
    \frac{1}{2\pi}\int_{\omega_{W}}^{\infty}\left| F_{\varepsilon}(\omega) \right|^{2}\, d\omega = I_{\varepsilon}(\sigma),
\end{equation}
and evaluate
\begin{equation}
    \overline{\omega}\left( W \right) = \frac{1}{2\pi I_{\varepsilon}(\sigma)}\int_{\omega_{W}}^{\infty}\omega\left| F_{\varepsilon}(\omega) \right|^{2}\, d\omega,\quad\quad\Delta = \langle\omega\rangle_{m} - \overline{\omega}\left( W \right).
\end{equation}
A positive value of $\Delta$ establishes that the proposed criterion for $W$-superoscillations is satisfied.

As a numerical example, take $n = 6, \alpha = 2, \delta = 0.08, \sigma = 0.5$. The bounded-spectrum reference ($\varepsilon=0$) has an upper spectral edge of $\omega_{B} = 1.08$. Table~\ref{tab:whole-line-binomial} presents the results calculated from the exact functions above, without large-$n$ or local plane-wave approximations, for several values of the smoothing width $\varepsilon$. Positive values of $\Delta$ confirm $W$-superoscillations for the chosen mask. Negative values mean that the criterion is not satisfied for this mask, but do not rule out a positive result with another mask.
\begin{table}[!htbp]
    \centering
    \caption{Whole-line binomial example with $n=6$, $\alpha=2$, $\delta=0.08$, and a centered Gaussian mask of width $\sigma=0.5$. The smoothing width $\varepsilon$ changes the selected weight $W$, the spectral threshold $\omega_W$, and the two mean frequencies. A positive margin $\Delta=\langle\omega\rangle_m-\bar\omega(W)$ certifies $W$-superoscillation for this mask.}
    \label{tab:whole-line-binomial}
    \small
    \setlength{\tabcolsep}{7pt}
    \renewcommand{\arraystretch}{1.25}
    \begin{tabular}{@{}cccccc@{}}
    \toprule
    $\varepsilon$ & $W$ & $\omega_{W}$ & $\langle\omega\rangle_{m}$ & $\overline{\omega}\left( W \right)$ & $\Delta$ \\
    \midrule
    0 & $2.21989 \times 10^{- 5}$ & 1.07997 & 1.97722 & 1.07999 & +0.89723 \\
    0.02 & $2.53690 \times 10^{- 5}$ & 1.10511 & 1.97722 & 1.11028 & +0.86693 \\
    0.10 & $5.37770 \times 10^{- 5}$ & 1.24495 & 1.97727 & 1.27037 & +0.70690 \\
    0.20 & $2.14383 \times 10^{- 4}$ & 1.41908 & 1.97742 & 1.47004 & +0.50738 \\
    0.40 & $3.90236 \times 10^{- 3}$ & 1.68388 & 1.97800 & 1.78824 & +0.18976 \\
    0.60 & $3.38660 \times 10^{- 2}$ & 1.85285 & 1.97888 & 2.01619 & \ensuremath{-}0.03731 \\
    1.00 & $2.28427 \times 10^{- 1}$ & 2.00251 & 1.98122 & 2.30992 & \ensuremath{-}0.32870 \\
    \bottomrule
    \end{tabular}
\end{table}

With $\varepsilon = 0.20$, for example, the mask selects a weight $W = 0.000214383$, yielding a masked mean frequency $\langle\omega\rangle_m=1.977418$. Selecting the same weight from the highest frequencies of the original spectrum gives an upper-tail mean of only $\bar{\omega}(W)=1.470042$. The $W$-superoscillation criterion is therefore satisfied with a margin of $\Delta=0.507376$. For the bounded-spectrum reference, the masked mean exceeds the actual band edge $\omega_B=1.08$ by approximately $0.89722$. At $\varepsilon = 0.02$, the positive-frequency weight beyond the original band edge, $\int_{1.08}^{\infty}p_{\varepsilon}(\omega)\, d\omega$, is $0.00164999$. This exceeds $W$ by a factor of approximately $65$, yet the criterion is satisfied with a substantial positive margin. The total leakage beyond a nominal band edge is therefore insufficient to determine whether the proposed inequality holds; the relevant quantity is the mean frequency of the upper tail with the selected weight. Similar results are obtained with masks having different shapes (not shown).

\begin{figure}[!htbp]
\centering
\includegraphics[width=0.48\textwidth]{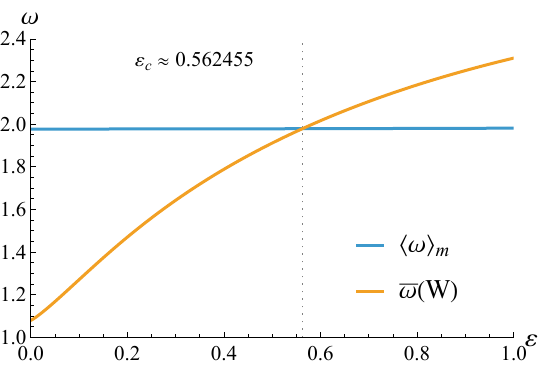}
\caption{\textbf{Effect of spectral smoothing on the $W$-superoscillation criterion.} Masked mean frequency $\langle\omega\rangle_m$ (blue) and spectral upper-tail mean $\overline{\omega}(W)$ (orange) at the same weight, as functions of the smoothing width $\varepsilon$, for $n=6$, $\alpha=2$, $\delta=0.08$, and a fixed Gaussian mask of width $\sigma=0.5$. The dotted line marks the crossing at $\varepsilon_c\simeq0.562455$. The mask certifies $W$-superoscillation for $0\leq\varepsilon<\varepsilon_c$.}
\label{fig:omegaVsEps}
\end{figure}
\begin{figure}[!htbp]
\centering
\includegraphics[width=0.48\textwidth]{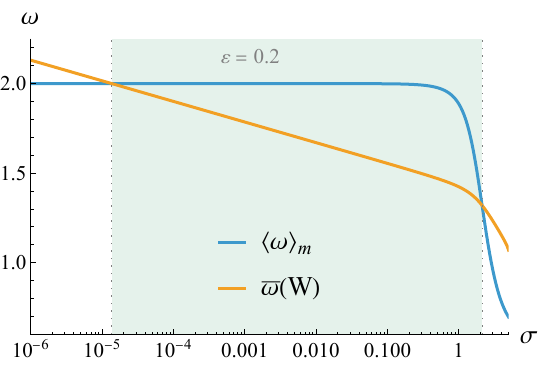}
\hfill
\includegraphics[width=0.48\textwidth]{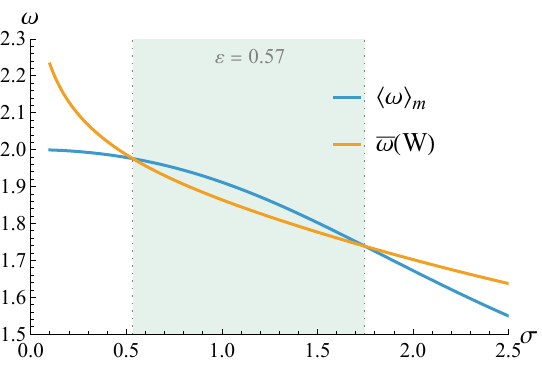}
\caption{\textbf{Gaussian mask widths that certify $W$-superoscillation.} Masked mean frequency $\langle\omega\rangle_m$ (blue) and spectral upper-tail mean $\overline{\omega}(W)$ (orange) at the same weight, as functions of the Gaussian mask width $\sigma$, for $n=6$, $\alpha=2$, and $\delta=0.08$. Left panel: $\varepsilon=0.20$, with a logarithmic horizontal scale; the crossings occur at $\sigma\simeq1.37530\times10^{-5}$ and $2.12384$. Right panel: $\varepsilon=0.57$, with a linear horizontal scale; the crossings occur at $\sigma\simeq0.533787$ and $1.748425$. The shaded regions indicate the intervals where $\Delta>0$, with dotted lines marking their endpoints. These numerical intervals apply to the family of centered Gaussian masks.}
\label{fig:gaussianWidthEps}
\end{figure}

For the Gaussian mask with $\sigma=0.5$, the margin $\Delta$ changes sign at $\varepsilon \simeq 0.562455$ (see Fig.~\ref{fig:omegaVsEps}). Beyond this value, this particular mask no longer certifies $W$-superoscillations. This does not rule out certification by another admissible mask. Indeed, as shown in Fig.~\ref{fig:gaussianWidthEps}, for $\varepsilon=0.57$ a suitable increase in $\sigma$ restores a positive margin.

As Fig.~\ref{fig:gaussianWidthEps} shows, for each of the two values of $\varepsilon$ plotted, the $W$-superoscillation criterion is satisfied over an intermediate range of Gaussian mask widths $\sigma$. For any fixed $\varepsilon>0$, the criterion fails for sufficiently small $\sigma$ (and hence sufficiently small $W$). In the case $\varepsilon=0$, the criterion reduces in the limit $W\to0$ to the standard condition for superoscillation at the origin, so the $W$-superoscillation criterion is always satisfied for sufficiently small $\sigma$.
\FloatBarrier

The sufficient condition in Sec.~\ref{sec:Wsuperoscillation-exclusion} rules out $W$-superoscillations for some values of $\varepsilon$. To apply it to the whole-line binomial family, use
\begin{equation}
    v_-=\frac{1}{\alpha},\qquad v_+=\alpha,\qquad
    \langle\omega\rangle
       =\frac{\alpha}{N_\varepsilon}
          \int_{\mathbb R}h_{\delta,\varepsilon}^2(x)D^{n-1}(x)\,dx.
\end{equation}
Here $\langle\omega\rangle$ is evaluated for $f_\varepsilon$ and therefore depends on $\varepsilon$. For $n=6$, $\alpha=2$, and $\delta=0.08$, Table~\ref{tab:all-mask-exclusion} reports the results of the test.
\begin{table}[!htbp]
    \centering
    \caption{Application of the exclusion test to the whole-line binomial family with $n=6$, $\alpha=2$, $\delta=0.08$, and various values of $\varepsilon$. The global mean $\langle\omega\rangle$ determines the comparison weight $W_*=(\langle\omega\rangle-0.5)/1.5$. An upper-tail mean $\bar\omega(W_*)\geq2$ rules out $W$-superoscillations. Failure of the test is inconclusive.}
    \label{tab:all-mask-exclusion}
    \small
    \setlength{\tabcolsep}{8pt}
    \renewcommand{\arraystretch}{1.2}
    \begin{tabular}{@{}ccccc@{}}
    \toprule
    $\varepsilon$ & $\langle\omega\rangle$ & $W_*$ & $\bar\omega(W_*)$ & All masks excluded \\
    \midrule
    1.50 & 1.91563346 & 0.94375564 & 1.99183755 & inconclusive \\
    1.60 & 1.92894411 & 0.95262941 & 2.00357851 & yes \\
    2.00 & 1.95939224 & 0.97292816 & 2.02646760 & yes \\
    4.00 & 1.99125634 & 0.99417090 & 2.03230429 & yes \\
    \bottomrule
    \end{tabular}
\end{table}

For example, at $\varepsilon=2$, the upper-tail mean $\bar\omega(W_*)$ exceeds the largest local frequency, $v_+=2$. Equation~\eqref{eq:all-mask-tail-certificate} therefore rules out $W$-superoscillations for all admissible masks, including displaced or disconnected masks and masks with weights close to one.

\subsection{A control example}
A high carrier frequency alone cannot produce $W$-superoscillations. Indeed, multiplying any function $f(x)$ by a phase factor $e^{i\kappa x}$ leaves the weight selected by any given mask unchanged and shifts both the masked mean frequency and the spectral upper-tail mean by $\kappa$. The $W$-superoscillation criterion is therefore invariant under arbitrary frequency translations. As a simple control example, consider a Gaussian wave packet with constant phase gradient,
\begin{equation}
    g(x) = e^{- x^{2}/\left( 2L^{2} \right)}e^{i\alpha x},\quad\quad L > 0.
\end{equation}
Its normalized spectrum is
\begin{equation}
    p(\omega) = \frac{L}{\sqrt{\pi}}e^{- L^{2}(\omega - \alpha)^{2}}.
\end{equation}
Every admissible real mask has $\langle\omega\rangle_{m} = \alpha$. In contrast, for every $0 < W < 1$, the upper-tail mean is strictly larger than $\alpha$. More explicitly, if $\phi$ and $\Phi$ are the standard normal density and cumulative distribution,
\begin{equation}
    {\overline{\omega}}(W) = \alpha + \frac{\phi\left( \Phi^{- 1}(1 - W) \right)}{\sqrt{2}\, L\, W} > \alpha.
\end{equation}
The same conclusion holds for any function with constant local frequency almost everywhere with respect to the spatial density $\rho$. In this case, every admissible mask yields the global mean frequency, whereas the upper-tail mean is strictly larger for every $0<W<1$.

\subsection{A periodic counterpart with discrete spectral leakage}
\label{sec:periodic-binomial}
Finally, I construct a variant that preserves the periodicity of the original binomial prototype. The function is square-integrable over one period and has an unbounded discrete spectrum for $\varepsilon>0$. Set $\delta=0$ to remove the sinc envelope $h_{\delta,0}(x)$ and periodize the smoothing factor $k_\varepsilon(x)$ from Eq.~\eqref{eq:kepsilon}. For even $n$, take $T=n\pi$ and $\Omega=2\pi/T=2/n$. For $\varepsilon>0$, define
\begin{equation}
    f_\varepsilon^{\mathrm{per}}(x)
      =2\pi k_\varepsilon^{\mathrm{per}}(x)b_n(x),
    \label{eq:periodic-binomial-family}
\end{equation}
where
\begin{equation}
    k_\varepsilon^{\mathrm{per}}(x)
      =\frac{1}{2\pi}
        \frac{\sum_{\ell\in\mathbb Z}k_\varepsilon(x+\ell T)}
             {\sum_{\ell\in\mathbb Z}k_\varepsilon(\ell T)}.
\end{equation}
The envelope $2\pi k_\varepsilon^{\mathrm{per}}$ is real, strictly positive, smooth, and periodic. The local frequency $\omega_{\mathrm{loc}}(x)=\operatorname{Im}[f_\varepsilon^{\mathrm{per},\prime}/f_\varepsilon^{\mathrm{per}}]=\alpha/D(x)$ therefore coincides everywhere with that of $b_n$. At $\varepsilon=0$, continuity gives $k_0^{\mathrm{per}}=1/(2\pi)$ and $f_0^{\mathrm{per}}=b_n$. For odd $n$, the construction uses the period $2\pi n$ and the corresponding frequency lattice.

The Fourier expansion of the periodic envelope is
\begin{align}
    2\pi k_\varepsilon^{\mathrm{per}}(x)
       &=\sum_{k\in\mathbb Z}q_k(\varepsilon)e^{ik\Omega x},
       &q_k(\varepsilon)&=\frac{\sech^2(k\Omega/\varepsilon)}{Z_\varepsilon},\\
    Z_\varepsilon&=\sum_{k\in\mathbb Z}\sech^2(k\Omega/\varepsilon),
       &\sum_k q_k&=1.
    \label{eq:periodic-smoothing-coefficients}
\end{align}
The Fourier series of $f_\varepsilon^{\mathrm{per}}$ is then
\begin{equation}
    f_\varepsilon^{\mathrm{per}}(x)
       =\sum_{k\in\mathbb Z}C_{\varepsilon,k}e^{ik\Omega x},\qquad
    C_{\varepsilon,k}=\sum_{j=0}^n c_j q_{k-\omega_j/\Omega}(\varepsilon).
    \label{eq:periodic-binomial-coefficients}
\end{equation}
Here $\omega_j/\Omega=n/2-j$ for even $n$ and $n-2j$ for odd $n$. For $\varepsilon>0$, the periodic envelope introduces spectral lines beyond the original band. At large positive $k$, the coefficients satisfy
\begin{equation}
    C_{\varepsilon,k}\sim
       \frac{4}{Z_\varepsilon}
       \left[\cosh\!\left(\frac{2}{n\varepsilon}\right)
          +\alpha\sinh\!\left(\frac{2}{n\varepsilon}\right)\right]^n
       e^{-2k\Omega/\varepsilon}
       \qquad(k\to+\infty).
    \label{eq:periodic-binomial-tail}
\end{equation}
The prefactor is strictly positive, so the spectrum is unbounded in the positive-frequency direction. At fixed $n$, $q_k\to\delta_{k0}$ as $\varepsilon\to0^+$, recovering the finite spectrum of $b_n$. The leading coefficients with $k\ne0$ are $q_{\pm1}$, of order $e^{-2\Omega/\varepsilon}$. In this limit, $f_\varepsilon^{\mathrm{per}}\to b_n$ in the periodic $H^1$ norm.

All spatial integrals are taken over one period, $-T/2\leq x<T/2$. The squared norm and the normalized spectral weights are
\begin{equation}
    N_\varepsilon^{\mathrm{per}}
       =4\pi^2\int_{-T/2}^{T/2}(k_\varepsilon^{\mathrm{per}})^2D^n\,dx
       =T\sum_k|C_{\varepsilon,k}|^2,\qquad
    p_k=\frac{T|C_{\varepsilon,k}|^2}{N_\varepsilon^{\mathrm{per}}}.
    \label{eq:periodic-binomial-norm}
\end{equation}
I use the periodized Gaussian amplitude mask
\begin{equation}
    m_\sigma^{\mathrm{per}}(x)
      =\frac{\sum_{\ell\in\mathbb Z}
                   e^{-(x+\ell T)^2/(2\sigma^2)}}
              {\sum_{\ell\in\mathbb Z}e^{-(\ell T)^2/(2\sigma^2)}}.
    \label{eq:periodic-gaussian-mask}
\end{equation}
The mask is smooth and real-valued, with $0<m_\sigma^{\mathrm{per}}\leq1$. For $\sigma\ll T$, the shifted copies contribute only exponentially small corrections to the original Gaussian near $x=0$. The spatial integrals, mask weight, and masked mean frequency are then
\begin{align}
    I_\varepsilon^{\mathrm{per}}
       &=4\pi^2\int_{-T/2}^{T/2}(m_\sigma^{\mathrm{per}})^2
                     (k_\varepsilon^{\mathrm{per}})^2D^n\,dx,\\
    J_\varepsilon^{\mathrm{per}}
       &=4\pi^2\alpha\int_{-T/2}^{T/2}(m_\sigma^{\mathrm{per}})^2
                     (k_\varepsilon^{\mathrm{per}})^2D^{n-1}\,dx,\qquad
    W=\frac{I_\varepsilon^{\mathrm{per}}}{N_\varepsilon^{\mathrm{per}}},\qquad
    \langle\omega\rangle_m
       =\frac{J_\varepsilon^{\mathrm{per}}}{I_\varepsilon^{\mathrm{per}}}.
\end{align}
To match the mask weight $W$, select the spectral lines in descending frequency order. Choose a boundary index $k_W$ such that
$\sum_{k>k_W}p_k\leq W\leq\sum_{k\geq k_W}p_k$, and include just enough weight from the line at $\omega_W=k_W\Omega$ to reach $W$. The resulting upper-tail mean is
\begin{equation}
    \bar\omega(W)=\frac{1}{W}\left[
       \sum_{k>k_W}k\Omega p_k
       +k_W\Omega\left(W-\sum_{k>k_W}p_k\right)\right].
    \label{eq:periodic-binomial-weight-tail}
\end{equation}

For the numerical example, take $n=6$, $\alpha=2$, and $\sigma=0.5$. The period is $T=6\pi$ and the spectral line spacing is $1/3$. Table~\ref{tab:periodic-binomial} reports the results obtained from the exact Fourier coefficients and numerical quadrature over one period.
\begin{table}[!htbp]
\centering
\caption{Periodic binomial example with $n=6$, $\alpha=2$, period $6\pi$, and a periodic Gaussian mask of width $\sigma=0.5$. The frequency $\omega_W$ identifies the boundary line, whose weight may be included fractionally. A positive margin $\Delta=\langle\omega\rangle_m-\bar\omega(W)$ certifies $W$-superoscillation for this mask. At $\varepsilon=0.02$, the leakage is nonzero and both means round to their values at $\varepsilon=0$.}
\label{tab:periodic-binomial}
\small
\setlength{\tabcolsep}{6pt}
\renewcommand{\arraystretch}{1.2}
\begin{tabular}{@{}cccccc@{}}
\toprule
$\varepsilon$ & $W$ & $\omega_W$ & $\langle\omega\rangle_m$ & $\bar\omega(W)$ & $\Delta$ \\
\midrule
0    & $4.62618\times10^{-5}$ & $1$   & 1.97720 & 1.00000 & $+0.97720$ \\
0.02 & $4.62618\times10^{-5}$ & $1$   & 1.97720 & 1.00000 & $+0.97720$ \\
0.10 & $4.79778\times10^{-5}$ & $1$   & 1.97721 & 1.02167 & $+0.95554$ \\
0.20 & $1.19410\times10^{-4}$ & $4/3$ & 1.97737 & 1.34521 & $+0.63215$ \\
0.40 & $3.12929\times10^{-3}$ & $5/3$ & 1.97798 & 1.71930 & $+0.25868$ \\
0.60 & $3.23726\times10^{-2}$ & $5/3$ & 1.97887 & 2.02876 & $-0.04989$ \\
1.00 & $2.27171\times10^{-1}$ & $2$   & 1.98121 & 2.28218 & $-0.30097$ \\
\bottomrule
\end{tabular}
\end{table}

For $\varepsilon=0$, the spectral selection draws its entire weight from the highest-frequency line, so $\bar{\omega}(W)=1$. At $\varepsilon=0.20$, the selection includes all lines above $\omega=4/3$ and about $3.99165\%$ of the weight of the line at $\omega=4/3$. The resulting upper-tail mean is $\bar\omega(W)\simeq1.34521423$, and the masked mean is $\langle\omega\rangle_m\simeq1.97736858$. The positive margin of $0.63215435$ establishes $W$-superoscillation in a periodic function with an unbounded discrete spectrum.

\begin{figure}[!htbp]
\centering
\includegraphics[width=\linewidth]{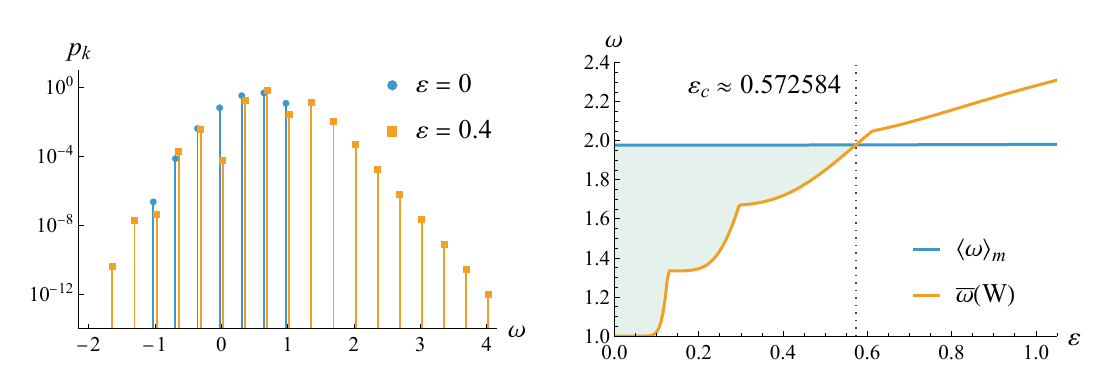}
\caption{\textbf{Discrete spectral leakage and $W$-superoscillations.} Periodic binomial example with $n=6$ and $\alpha=2$. The left panel shows the discrete spectral weights $p_k$ for $\varepsilon=0$ (blue) and $\varepsilon=0.4$ (orange), with a slight horizontal offset for visibility. The right panel compares the masked mean frequency $\langle\omega\rangle_m$ (blue) with the upper-tail mean $\bar\omega(W)$ at the same weight (orange), as functions of $\varepsilon$ for $\sigma=0.5$. Shading indicates a positive margin, and the dotted line marks the crossing at $\varepsilon_c\simeq0.572584$. Changes in slope occur when the boundary line of the spectral selection changes.}
\label{fig:periodic-binomial}
\end{figure}

For this fixed mask, Fig.~\ref{fig:periodic-binomial} shows that the two means first cross at $\varepsilon\simeq0.572584$, where the margin changes sign. As in the whole-line example, this crossing marks where the chosen mask ceases to certify $W$-superoscillation. Other masks may still satisfy the criterion.

\FloatBarrier
\section{Gaussian and bounded-spectrum vortices}
\label{sec:vortex}
To illustrate $W$-superoscillations in two dimensions, I now consider two fields with unit-charge vortices. The Laguerre--Gaussian (LG) field has an unbounded spectrum, and the reference field has a spectrum confined to a disk. The two fields share the same phase gradient near the vortex core, where the superoscillatory behavior occurs. Standard superoscillations are possible only for the disk-spectrum vortex, which has a finite band edge. Both vortices satisfy the $W$-superoscillation criterion at arbitrarily small weights $W$ when the mask width and the distance of its center from the vortex core decrease in fixed proportion.

\subsection{Directional selection with a displaced mask}
\label{sec:vortex-directional}
Write $\mathbf r=(x,y)$ and $\boldsymbol\omega=(\omega_x,\omega_y)$, with Fourier convention $F(\boldsymbol\omega)=\int f(\mathbf r)e^{-i\boldsymbol\omega\cdot\mathbf r}\,d^2r$ and squared norm $N=(2\pi)^{-2}\int |F|^2\,d^2\omega$. To test for superoscillations along the positive $y$ direction, I use the marginal spectral density
\begin{equation}
    p_y(q)=\frac{1}{(2\pi)^2N}\int_{-\infty}^{\infty}|F(\omega_x,q)|^2\,d\omega_x,
    \qquad q=\omega_y.
\end{equation}
The threshold $\omega_W$ and upper-tail mean $\bar\omega(W)$ are defined as before, now using $p_y$. Thus the spectral selection is a half-plane $\omega_y>\omega_W$, rather than a radial tail.

For a vortex with a real radial envelope,
\begin{equation}
    f(x,y)=(x+iy)h(r),\qquad
    \boldsymbol\omega_{\mathrm{loc}}=\frac{(-y,x)}{r^2},\qquad
    r=\sqrt{x^2+y^2},
\end{equation}
where the phase gradient is evaluated away from zeros. I use the Gaussian mask centered at $(d,0)$
\begin{equation}
    m_{d,\sigma}(x,y)=\exp\left[-\frac{(x-d)^2+y^2}{2\sigma^2}\right],\qquad d>0.
\end{equation}
Since $\operatorname{Im}(f^*\partial_y f)=xh^2$, the required quantities are
\begin{equation}
    \begin{gathered}
    I=\int m^2r^2h^2\,d^2r,\qquad J=\int m^2xh^2\,d^2r,\\
    W=I/N,\qquad \langle\omega_y\rangle_m=J/I,\qquad
    \Delta=\langle\omega_y\rangle_m-\bar\omega(W).
    \end{gathered}
    \label{eq:vortex-mask-integrals}
\end{equation}
The mask satisfies the $W$-superoscillation criterion if $\Delta>0$. A circularly symmetric mask centered on the vortex core gives $\langle\omega_y\rangle_m=0$ by symmetry and cannot satisfy this directional criterion. The current density $\operatorname{Im}(f^*\partial_y f)$ remains nonsingular even at zeros of the field.

\subsection{The unbounded LG spectrum}
I consider an LG field at the beam waist with radial index zero and topological charge $+1$
\begin{equation}
    \begin{gathered}
    f_{\mathrm{LG}}(x,y)=(x+iy)e^{-r^2/(2s^2)},\qquad N_{\mathrm{LG}}=\pi s^4,\\
    F_{\mathrm{LG}}(\boldsymbol\omega)=-2\pi i s^4(\omega_x+i\omega_y)e^{-s^2|\boldsymbol\omega|^2/2}.
    \end{gathered}
\end{equation}
Here $s>0$, with $s=w/\sqrt2$ for the usual field envelope $e^{-r^2/w^2}$. Completing the square in the Gaussian factor of the masked intensity gives
\begin{equation}
    \tau^2=\frac{s^2\sigma^2}{s^2+\sigma^2},\qquad
    b=\frac{ds^2}{s^2+\sigma^2},\qquad E=e^{-d^2/(s^2+\sigma^2)},
\end{equation}
and hence the exact expressions
\begin{equation}
    W=\frac{\tau^2(\tau^2+b^2)}{s^4}E,\qquad
    \langle\omega_y\rangle_m=\frac{b}{\tau^2+b^2}.
    \label{eq:lg-mask-exact}
\end{equation}
These include the full beam envelope and mask, without a linear-core approximation.

The directional spectral density and its upper-tail weight are
\begin{equation}
    \begin{aligned}
    p_{\mathrm{LG},y}(q)&=\frac{s}{\sqrt\pi}\left(s^2q^2+\frac12\right)e^{-s^2q^2},\\
    T_{\mathrm{LG}}(t)&=\frac12\erfc(t)+\frac{te^{-t^2}}{2\sqrt\pi},\qquad t=s\omega_W.
    \end{aligned}
\end{equation}
For a given weight $W$, solving $T_{\mathrm{LG}}(t)=W$ determines $t$. The upper-tail mean is then
\begin{equation}
    \bar\omega_{\mathrm{LG}}(W)=\frac{e^{-t^2}(t^2+3/2)}{2s\sqrt\pi\,W}.
    \label{eq:lg-tail-mean}
\end{equation}
For $d=\sigma=0.1s$, $W=1.93167\times10^{-4}$ and $s\langle\omega_y\rangle_m=5.02488$, whereas $s\bar\omega(W)=3.07897$, so this mask certifies $W$-superoscillation in the LG field. Notice that the $y$ component of the phase gradient at the mask center is $1/d=10/s$, which is about twice the masked mean frequency.

\subsection{Comparison with a vortex with a bounded disk spectrum}
As a reference with bounded spectral support, let us consider
\begin{equation}
    \begin{gathered}
    F_B(\boldsymbol\omega)=-i\frac{16\pi}{K^4}(\omega_x+i\omega_y)
    \mathbf1_{\{|\boldsymbol\omega|<K\}},\qquad K>0,\\
    f_B(x,y)=(x+iy)h_B(r),\qquad h_B(r)=\frac{8J_2(Kr)}{K^2r^2},\qquad h_B(0)=1.
    \end{gathered}
\end{equation}
Here $J_2$ is the Bessel function of the first kind of order two. This superposition of Bessel vortices belongs to $H^1(\mathbb R^2)$ and has spectral edge $K$. Its squared norm is $N_B=32\pi/K^4$, and its marginal spectral density along $y$, with $u=q/K$, is
\begin{equation}
    p_{B,y}(q)=\frac{4}{3\pi K}\sqrt{1-u^2}(1+2u^2),\qquad |u|<1,
\end{equation}
and zero otherwise. Define the dimensionless tail weight and first moment by
\begin{equation}
    \begin{aligned}
    T_B(u)&=\frac12-\frac{\arcsin u}{\pi}
    -\frac{u\sqrt{1-u^2}(1+2u^2)}{3\pi},\\
    H_B(u)&=\frac{4}{15\pi}(3+2u^2)(1-u^2)^{3/2}.
    \end{aligned}
\end{equation}
The threshold and upper-tail mean are then determined by
\begin{equation}
    T_B(\omega_W/K)=W,\qquad
    \bar\omega_B(W)=\frac{K H_B(\omega_W/K)}{W}\leq K.
\end{equation}
The spatial quantities follow from Eq.~\eqref{eq:vortex-mask-integrals} with $h=h_B$. A masked mean frequency above $K$ certifies both $W$-superoscillations and superoscillations in the standard sense.

I choose $K$ by matching the directional second moments of the two vortices, which gives
\begin{equation}
    \langle\omega_y^2\rangle_{\mathrm{LG}}=\frac1{s^2},\qquad
    \langle\omega_y^2\rangle_B=\frac{K^2}{3},\qquad K=\frac{\sqrt3}{s}.
\end{equation}
This choice unifies the rms spectral scale and mask geometry of the two examples, but the different normalized intensity profiles give different selected weights. Each spectral-tail mean must therefore use its own field's actual $W$. Table~\ref{tab:vortex-equal-geometry} gives the results for two mask widths $\sigma$, with $d=\sigma$ in both cases.
\begin{table}[!htbp]
\centering
\caption{LG and disk-spectrum vortices at equal directional second spectral moment $1/s^2$ and equal mask geometry $d=\sigma$. Each spectral-tail mean uses the corresponding transmitted weight $W$. Frequencies and margins are multiplied by $s$; $\Delta>0$ indicates a passing mask.}
\label{tab:vortex-equal-geometry}
\small
\setlength{\tabcolsep}{7pt}
\renewcommand{\arraystretch}{1.25}
\begin{tabular}{@{}cccccc@{}}
\toprule
Field & $\sigma/s$ & $W$ & $s\langle\omega_y\rangle_m$ & $s\bar\omega(W)$ & $s\Delta$ \\
\midrule
LG & 0.10 & $1.93167\times10^{-4}$ & 5.02488 & 3.07897 & +1.94590 \\
Disk & 0.10 & $5.52760\times10^{-5}$ & 5.01250 & 1.73071 & +3.28178 \\
LG & 0.20 & $2.79220\times10^{-3}$ & 2.54902 & 2.58010 & \ensuremath{-}0.03108 \\
Disk & 0.20 & $8.39595\times10^{-4}$ & 2.52500 & 1.72383 & +0.80116 \\
\bottomrule
\end{tabular}
\end{table}

At $\sigma=0.1s$, both fields pass. At $\sigma=0.2s$, the disk-spectrum field still passes, while the LG mask narrowly fails despite yielding a slightly larger masked mean. The distinction comes from the global spectrum and the selected weight, despite identical local phase gradients. As shown in Sec.~\ref{sec:vortex-core}, a different Gaussian mask satisfies the criterion for the LG field at this same weight. For the disk, both reported means also exceed the true edge $K=\sqrt3/s$.

\begin{figure}[!htbp]
\centering
\includegraphics[width=\linewidth]{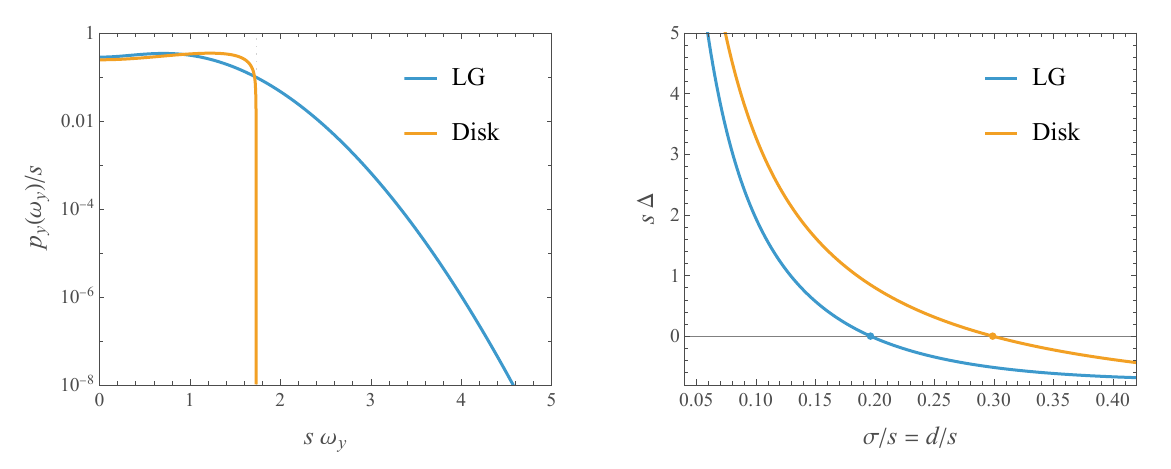}
\caption{\textbf{Directional spectra and $W$-superoscillation margins for two vortices.} LG and disk-spectrum vortices with equal rms spectral width. Left panel: positive halves of the directional spectral densities; the disk spectrum vanishes beyond $s\omega_y=\sqrt3$. Right panel: criterion margins for the same mask geometry $d=\sigma$.}
\label{fig:9}
\end{figure}

Figure~\ref{fig:9} shows the different directional spectral tails and the criterion margins. The first crossings along $d=\sigma$ occur at $\sigma/s\simeq0.196388$ for LG and $0.299073$ for the disk. These are thresholds for this family of masks. The disk mask integrals were evaluated by Gaussian quadrature and checked by independent polar integration; its tail formulas were checked against direct integration of the marginal.

\subsection{Shrinking toward the vortex core}
\label{sec:vortex-core}
Let $d=c\sigma$ with $c>0$ fixed and take the limit $\sigma/s\to0$. The exact LG formulas give
\begin{equation}
    \begin{aligned}
    W&=(1+c^2)(\sigma/s)^4\left[1+O\bigl((\sigma/s)^2\bigr)\right],\\
    \langle\omega_y\rangle_m&=\frac{c}{1+c^2}\frac1\sigma
    \left[1+O\bigl((\sigma/s)^2\bigr)\right].
    \end{aligned}
    \label{eq:lg-core-asymptotics}
\end{equation}
Both the sampled area and the intensity near the core scale as $\sigma^2$, giving $W\propto\sigma^4$.

At fixed transmitted weight $W$, eliminating $\sigma$ from the leading-order expressions in Eq.~\eqref{eq:lg-core-asymptotics} gives
\[
    s\langle\omega_y\rangle_m\simeq
    \frac{c}{(1+c^2)^{3/4}}W^{-1/4}.
\]
This leading-order expression is maximal at $c=\sqrt{2}$. For example, consider the LG field in Table~\ref{tab:vortex-equal-geometry} at the weight $W\simeq2.79220\times10^{-3}$, for which the mask with $d=\sigma=0.2s$ fails the criterion. For $d=\sqrt{2}\sigma$, the same weight is obtained at $\sigma\simeq0.181332s$. The exact expressions in Eq.~\eqref{eq:lg-mask-exact} then give $s\Delta\simeq0.07596$. Thus, the LG field is $W$-superoscillatory at this weight as well.

For the Gaussian spectral tail, as $t=s\omega_W\to\infty$,
\begin{equation}
    W\sim\frac{te^{-t^2}}{2\sqrt\pi},\qquad
    s\bar\omega_{\mathrm{LG}}(W)=t+\frac1{2t}+O(t^{-3}).
\end{equation}
Consequently, $\bar\omega_{\mathrm{LG}}(W)$ grows only as $s^{-1}\sqrt{4\log(s/\sigma)}$, whereas the masked mean grows as $1/\sigma$ and eventually exceeds it for every fixed $c>0$. This proves $W$-superoscillation independently of the numerical examples. For the disk-spectrum vortex, $W\sim\pi(1+c^2)\sigma^4/N_B$, and the masked mean has the same leading behavior. Since $\bar\omega_B(W)\to K$, the criterion is also satisfied for sufficiently small $\sigma$.

The limiting procedure matters. For the LG field, taking $\sigma\to0$ at fixed $d>0$ makes the masked mean tend to $1/d$, while the upper-tail mean diverges. The criterion therefore fails for sufficiently small $\sigma$. At $d=0$, the masked mean vanishes by symmetry. The successful limit along $d=c\sigma$ combines a shrinking mask with a mask center approaching the vortex core.

More generally, suppose that $f=C(x+iy)+O(r^2)$ near the vortex core, with $C\neq0$, and that its derivatives admit the corresponding expansions. If $f\in H^1(\mathbb R^2)$ and has a finite fourth spectral moment along $y$, then $W\propto\sigma^4$ and the same leading expression for the masked mean applies. H\"older's inequality yields
\begin{equation}
    |\bar\omega(W)|\leq W^{-1/4}
    \left[\int_{\omega_W}^{\infty}|q|^4p_y(q)\,dq\right]^{1/4}
    =o(W^{-1/4}).
\end{equation}
Along $d=c\sigma$, the masked mean grows as $W^{-1/4}$ and therefore eventually exceeds the upper-tail mean. The criterion is thus satisfied for sufficiently small $\sigma$. Both examples satisfy this condition on the fourth spectral moment, which requires more regularity along $y$ than the general $H^1$ assumption.

\FloatBarrier
\section{A bounded spectrum with a weak extended pedestal}
\label{sec:bounded-pedestal}
As mentioned, standard and weight-based criteria for superoscillations may give different outcomes even when the spectrum is bounded. This is, however, not necessarily a weakness of the $W$-superoscillation concept. For example, an arbitrarily weak spectral component at a sufficiently high frequency changes the exact band edge, thus drastically affecting the outcome of the standard criterion, even if the measured central oscillations and most of the spectrum barely change. On the other hand, $W$-superoscillations at finite weight $W$ are less sensitive to such features and can hence better reflect the physical properties of the system. To demonstrate this reduced sensitivity, in this section I construct an example with two broad, weak spectral pedestals.

\subsection{Construction of the example}
Let us start with the bounded-spectrum square-integrable reference $f_0(x)$ defined in Eq.\ (\ref{eq:f0}), with Fourier transform $F_0(\omega)$. Its upper spectral edge is $B_0=1+\delta$. Next, choose $L>B_0$, set $K=L+2B_0$, and define the envelope function
\begin{equation}
    r_L(x)=\frac{\sin(Lx)}{Lx}\cos(Kx).
\end{equation}
Now define
\begin{equation}
    f_\lambda(x)=[1+\lambda r_L(x)]f_0(x),\qquad 0<\lambda<1.
    \label{eq:pedestal-field}
\end{equation}
Here $\lambda$ controls the pedestal strength, while $L$ controls its spectral extent. Since $|r_L|\leq1$, the multiplier of $f_0$ is strictly positive. It follows that the local frequency $\omega_{\mathrm{loc}}(x)$ is unchanged and independent of $\lambda$. Moreover, $|f_\lambda-f_0|\leq\lambda|f_0|$ pointwise, so even the relative amplitude change is uniformly controlled.

To see the spectral pedestal explicitly, define first
\begin{equation}
    P_L(\nu)=\frac{1}{4L}\int_{\nu-L}^{\nu+L}F_0(u)\,du.
    \label{eq:pedestal-profile}
\end{equation}
The Fourier transform of~\eqref{eq:pedestal-field} is then
\begin{equation}
    F_\lambda(\omega)=F_0(\omega)+\lambda \left[P_L(\omega-K)+P_L(\omega+K)\right].
    \label{eq:pedestal-spectrum}
\end{equation}
The two added bands occupy $[B_0,B_1]$ and $[-B_1,-B_0]$, where
\begin{equation}
    B_1=K+L+B_0=2L+3B_0.
\end{equation}
They are disjoint from the original band up to endpoints of zero measure. Since $f_0(0)=1$, $\int F_0(u)\,du=2\pi$, and therefore
\begin{equation}
    P_L(\nu)=\frac{\pi}{2L}\qquad(|\nu|\leq L-B_0).
\end{equation}
Thus the positive-frequency pedestal has exactly constant amplitude $\lambda\pi/(2L)$ over $3B_0\leq\omega\leq2L+B_0$. An equally long flat part occurs on the negative side. The short transition regions retain the structure of the original packets. The full spectrum vanishes outside $[-B_1,B_1]$ and is nonzero arbitrarily close to both outer edges.

Choose $L$ large enough that $B_1>\alpha$. For every nonzero $\lambda$, the actual symmetric band edge is then $B_1$, while $|\omega_\mathrm{loc}|\leq\alpha<B_1$ everywhere the field is nonzero. The full field consequently fails the conventional superoscillation criterion everywhere.

\subsection{The W-superoscillation criterion and the discarded fraction of the squared norm}
Set
\begin{equation}
    E_L=\frac{1}{2\pi}\int_{-\infty}^{\infty}|P_L(\nu)|^2\,d\nu,
    \qquad
    V_L=\frac{1}{2\pi}\int_{-\infty}^{\infty}\nu|P_L(\nu)|^2\,d\nu.
\end{equation}
Each added band contributes $\lambda^2E_L$ to the squared $L^2$ norm, and the positive band's first moment is $\lambda^2(KE_L+V_L)$. Orthogonality gives
\begin{equation}
    N_\lambda=N_0+2\lambda^2E_L,\qquad
    \tau_\lambda\equiv\frac{\|f_\lambda-f_0\|_2^2}{N_\lambda}
       =\frac{2\lambda^2E_L}{N_\lambda}.
    \label{eq:pedestal-removed-weight}
\end{equation}
All functions belong to $H^1(\mathbb R)$ because their spectra are square-integrable and compactly supported.

For a fixed real mask, write
\begin{align}
    I_j&=\int m^2r_L^j|f_0|^2\,dx,&
    J_j&=\int m^2r_L^j|f_0|^2\frac{\alpha}{D(x)}\,dx,
       \qquad j=0,1,2,\\
    I_\lambda&=I_0+2\lambda I_1+\lambda^2I_2,&
    J_\lambda&=J_0+2\lambda J_1+\lambda^2J_2.
\end{align}
Then $W_\lambda=I_\lambda/N_\lambda$ and
$\langle\omega\rangle_{m,\lambda}=J_\lambda/I_\lambda$. Although the pointwise phase gradient is unchanged, the masked mean can change because the intensity weights change.

For any selection of spectral weight $W_\lambda$, the contribution at frequencies at most $B_0$ cannot exceed $B_0$ times its weight. Including the entire excess first moment above $B_0$ therefore yields the bound
\begin{equation}
    \bar\omega_\lambda(W_\lambda)
       \leq B_0+
       \frac{\lambda^2[(K-B_0)E_L+V_L]}{I_\lambda}.
    \label{eq:pedestal-tail-bound}
\end{equation}
Consequently, a sufficient condition for $W$-superoscillation is
\begin{equation}
    J_\lambda-B_0I_\lambda
        >\lambda^2[(K-B_0)E_L+V_L].
    \label{eq:pedestal-sufficient-test}
\end{equation}
If the reference mask satisfies $J_0/I_0>B_0$, the left-hand side of Eq.~\eqref{eq:pedestal-sufficient-test} has a strictly positive limit as $\lambda\to0$, whereas the right-hand side tends to zero. Thus, for this fixed mask and fixed $L$, $f_\lambda$ satisfies the $W$-superoscillation criterion for all sufficiently small $\lambda$. At the same time,
\begin{equation}
    \frac{\tau_\lambda}{W_\lambda}
       =\frac{2\lambda^2E_L}{I_\lambda}\longrightarrow0.
    \label{eq:pedestal-error-over-W}
\end{equation}
Thus, the squared relative $L^2$ error $\tau_\lambda$ in approximating $f_\lambda$ by the conventionally superoscillating field $f_0$ can be made smaller than $cW_\lambda$ for any prescribed $c>0$. Conversely, at fixed $\lambda>0$, a Gaussian mask shrinking about the origin has $\langle\omega\rangle_m\to\alpha$, while $\bar\omega_\lambda(W)\to B_1$ as $W\to0$. Such masks eventually fail. The distinction established here is therefore a finite-weight effect, consistent with the recovery of the usual band-edge comparison in the zero-weight limit.

\subsection{A quantitative example and its physical interpretation}
Take the reference parameters $n=6$, $\alpha=2$, $\delta=0.08$, and the Gaussian mask with $\sigma=0.5$. Choose $L=20$, giving
\begin{equation}
    B_0=1.08,\qquad K=22.16,\qquad B_1=43.24.
\end{equation}
The flat part of the positive-frequency pedestal runs from $3.24$ to $41.08$. Its transition regions have width $2B_0$ at either end. The profile integrals are
\begin{equation}
    E_L\simeq0.186304139828,\qquad
    V_L\simeq0.163351057467.
\end{equation}
For every nonzero $\lambda$, the actual band edge is $43.24$, whereas it is $1.08$ at $\lambda=0$. The maximum local frequency is $2$ in all cases. Table~\ref{tab:bounded-pedestal} lists the results for five values of $\lambda$.
\begin{table}[!htbp]
\centering
\caption{Effect of the pedestal amplitude $\lambda$ on the bounded-spectrum example with $n=6$, $\alpha=2$, $\delta=0.08$, $L=20$, and Gaussian mask width $\sigma=0.5$. The margin is $\Delta=\langle\omega\rangle_{m,\lambda}-\bar\omega_\lambda(W_\lambda)$, and $\tau_\lambda$ is the fraction of the squared norm removed by filtering out both pedestals. The spectral edge is $1.08$ at $\lambda=0$ and $43.24$ for every nonzero $\lambda$ shown.}
\label{tab:bounded-pedestal}
\small
\setlength{\tabcolsep}{5pt}
\renewcommand{\arraystretch}{1.2}
\begin{tabular}{@{}cccccc@{}}
\toprule
$\lambda$ & $W_\lambda$ & $\langle\omega\rangle_{m,\lambda}$ & $\bar\omega_\lambda(W_\lambda)$ & $\Delta$ & $\tau_\lambda$ \\
\midrule
0    & $2.21989\times10^{-5}$ & 1.977216 & 1.079985 & $+0.897231$ & 0 \\
0.01 & $2.22144\times10^{-5}$ & 1.977250 & 1.080417 & $+0.896833$ & $8.74620\times10^{-10}$ \\
0.10 & $2.23694\times10^{-5}$ & 1.977566 & 1.122909 & $+0.854657$ & $8.74620\times10^{-8}$ \\
0.25 & $2.26907\times10^{-5}$ & 1.978141 & 1.344464 & $+0.633677$ & $5.46637\times10^{-7}$ \\
0.50 & $2.34011\times10^{-5}$ & 1.979211 & 2.105784 & $-0.126573$ & $2.18655\times10^{-6}$ \\
\bottomrule
\end{tabular}
\end{table}

Table~\ref{tab:bounded-pedestal} shows that the $W$-superoscillation criterion is satisfied for all listed values of $\lambda$ except $\lambda=0.5$, whereas the standard criterion is satisfied only at $\lambda=0$. The relative $L^2$ error $\sqrt{\tau_\lambda}$ remains below $0.15\%$ in all cases shown.

A weak spectral pedestal can thus prevent a field from satisfying the standard superoscillation criterion even when its local frequency is unchanged. At fixed $L$ and mask, the $W$ criterion still classifies the field as superoscillatory if the pedestal is sufficiently weak. If the pedestal lies below the sensitivity relevant to an experiment, or is removed by the apparatus, this retained classification can describe the experimentally accessible fast oscillations more faithfully than the exact support edge.

The pedestal in this example is coherent and deterministic. A noisy background can alter the local phase gradient, especially at low intensity, and can therefore affect the superoscillation criterion differently.

\FloatBarrier
\section{Nearby bandlimited functions with the same local frequency}
\label{sec:bandlimited-approximation}
I now show that the $W$-superoscillation criterion guarantees the existence of a nearby function with a finite, generally asymmetric spectral band and the same local frequency at a point inside the mask. The local frequency exceeds the upper edge of this band, while its lower edge is unrestricted. I measure closeness by the squared relative $L^2$ error, $\|f-f_c\|_2^2/N$, where $N=\|f\|_2^2$. A bound of order $W$ on this quantity gives a relative $L^2$ error of order $\sqrt W$.

\textbf{Proposition.} Let $0\ne f\in H^1(\mathbb R)$ satisfy the $W$-superoscillation criterion for an admissible mask $m$. Here, the mask $m$ is understood to be continuous wherever $f\ne0$, as allowed by the assumption that $f,mf\in H^1(\mathbb R)$. There exist an upper edge $\omega_B$, a point $x_0$ with $m(x_0)>0$ and $f(x_0)\ne0$, and a smooth function $f_c$ with spectrum in $[-L,\omega_B]$ for some finite $L$, such that
\begin{equation}
    \boxed{\begin{gathered}
    f_c(x_0)=f(x_0),\qquad
    f_c'(x_0)=f'(x_0),\\
    \omega_{\mathrm{loc},c}(x_0)
       =\omega_{\mathrm{loc}}(x_0)>\omega_B,\qquad
    \frac{\|f-f_c\|_2^2}{N}<W.
    \end{gathered}}
    \label{eq:one-sided-W-approximation}
\end{equation}
Here $f'(x_0)$ is the pointwise derivative, which exists almost everywhere for $f\in H^1(\mathbb R)$. Moreover, the point $x_0$ may be prescribed in advance, provided that $f$ is differentiable and nonzero there, $m(x_0)>0$, and $\omega_{\mathrm{loc}}(x_0)>\bar\omega(W)$. The approximant has local frequency above $\omega_B$ on an open interval about $x_0$ contained in $\{x:m(x)>0\}$.

\textbf{Proof and construction.} By Eq.~\eqref{eq_omegam_vs_omegaloc}, the inequality $\langle\omega\rangle_m>\bar\omega(W)$ guarantees the existence of at least one differentiability point $x_0$ with $m(x_0)>0$, $f(x_0)\ne0$, and $\omega_{\mathrm{loc}}(x_0)>\bar\omega(W)$. Fix any such point and choose $\omega_B$ so that
\begin{equation}
    \bar\omega(W)<\omega_B<\min\!\left\{\langle\omega\rangle_m,\omega_{\mathrm{loc}}(x_0)\right\}.
    \label{eq:one-sided-edge-choice}
\end{equation}
The upper-tail weight $\tau_+(\omega_B)=\int_{\omega_B}^{\infty}p(\omega)\,d\omega$ is strictly smaller than $W$. Otherwise, the highest-frequency portion of the spectrum carrying weight $W$ would have mean frequency at least $\omega_B$. The upper edge may have either sign. It can be chosen positive if both $\langle\omega\rangle_m$ and $\omega_{\mathrm{loc}}(x_0)$ are positive.

For $L>|\omega_B|$, set $a=(L+\omega_B)/2$, $c=(\omega_B-L)/2$, and define
\begin{equation}
    g_L(x)=\frac{1}{2\pi}\int_{-L}^{\omega_B}F(\omega)e^{i\omega x}\,d\omega,
    \qquad r_{j,L}=f^{(j)}(x_0)-g_L^{(j)}(x_0),\quad j=0,1.
\end{equation}
Introduce the two kernels
\begin{equation}
    u_a(t)=\frac{\sin(at)}{at},\qquad
    v_a(t)=-\frac{3}{a^2}u_a'(t),
\end{equation}
with their continuous values at zero, so that $u_a(0)=v_a'(0)=1$ and $u_a'(0)=v_a(0)=0$. Put $t=x-x_0$ and define
\begin{equation}
    f_c(x)=g_L(x)+e^{ict}
       \left[r_{0,L}u_a(t)+(r_{1,L}-icr_{0,L})v_a(t)\right].
    \label{eq:one-sided-jet-construction}
\end{equation}
Both kernels have spectrum in $[-a,a]$, and the modulation shifts this interval to $[c-a,c+a]=[-L,\omega_B]$. The correction has value $r_{0,L}$ and derivative $r_{1,L}$ at $x_0$, including the derivative of the modulation factor. Thus $f_c$ has the prescribed value, derivative, and local frequency. For this fixed band, it is also the unique function minimizing the $L^2$ distance from $f$ under the two interpolation constraints. Its error is
\begin{equation}
    \frac{\|f-f_c\|_2^2}{N}
       =\tau_+(\omega_B)+\int_{-\infty}^{-L}p(\omega)\,d\omega
        +\frac{\pi|r_{0,L}|^2}{Na}
        +\frac{3\pi|r_{1,L}-icr_{0,L}|^2}{Na^3}.
    \label{eq:one-sided-exact-error}
\end{equation}
To prove these claims, first note that $f-g_L$ is orthogonal to every function in the band. The kernels $u_a$ and $v_a$ are orthogonal, with squared norms $\pi/a$ and $3\pi/a^3$. Translation and modulation preserve these properties. Pythagoras therefore gives~\eqref{eq:one-sided-exact-error}. Any other admissible function is $f_c+h$, where $h$ has spectrum in the same band and $h(x_0)=h'(x_0)=0$. The demodulated function $q(t)=e^{-ict}h(x_0+t)$ has spectrum in $[-a,a]$ and satisfies $q(0)=q'(0)=0$. Fourier inversion then implies that $q$ is orthogonal to both $u_a$ and $v_a$, so $h$ is orthogonal to the correction in~\eqref{eq:one-sided-jet-construction}. The squared distance from $f$ consequently increases by $\|h\|_2^2$, proving uniqueness and optimality. This is a special case of minimum-energy interpolation with amplitude and derivative constraints~\cite{ferreira_nyquist_2006,lee_prescribed_2014}, applied to the projection residual $f-g_L$.

Finally, $f\in H^1$ implies $\omega F\in L^2$ and, by Cauchy--Schwarz with the weight $1+\omega^2$, $F\in L^1$. At fixed $f,x_0,\omega_B$, it follows that $r_{0,L}=O(1)$ and $r_{1,L}=O(L^{1/2})$. Since $a\sim L/2$ and $c=O(L)$, it follows that $r_{1,L}-icr_{0,L}=O(L)$. Both correction terms in~\eqref{eq:one-sided-exact-error} are therefore $O(L^{-1})$. The lower-tail weight also tends to zero. The squared relative error therefore tends to $\tau_+(\omega_B)<W$, proving~\eqref{eq:one-sided-W-approximation} for sufficiently large finite $L$. The smoothness of $f_c$, its nonzero value at $x_0$, and the continuity of $m$ give the stated open interval.

The construction does not bound $L$ or the width of the superoscillatory interval, nor does it preserve the local frequency throughout the mask. For smooth fields, pointwise matching also gives approximate agreement of the local frequencies in a sufficiently small neighborhood. Controlling the size of that neighborhood relative to the mask requires additional bounds on spatial variation beyond small $W$. A further limitation of the present construction is that the approximating spectral band is generally asymmetric, with no restriction on how far it may extend towards negative frequencies. Establishing a similar approximation result for a symmetric band while preserving the original local frequency may require additional assumptions and is left for future work.

As an example, take the smoothed binomial function with $n=6$, $\alpha=2$, $\delta=0.08$, $\sigma=0.5$, and $\varepsilon=0.20$, as in Sec.~\ref{sec:binomial}. Choose $x_0=0$, $\omega_B=1.8$, and $L=4$, so the approximating band is $[-4,1.8]$, with $a=2.9$ and $c=-1.1$. The upper edge satisfies~\eqref{eq:one-sided-edge-choice}, since $\bar\omega(W)\simeq1.470042<1.8<\langle\omega\rangle_m\simeq1.977418<\omega_{\mathrm{loc}}(0)=2$. Direct spectral integration gives
\begin{equation}
    r_{0,4}\simeq0.00394626,\qquad r_{1,4}\simeq0.00749799\,i,
\end{equation}
and
\begin{equation}
    \frac{\|f_{0.20}-f_c\|_2^2}{N_{0.20}}
       \simeq1.27562\times10^{-7}
       < W\simeq2.14383\times10^{-4}.
    \label{eq:binomial-corrected-error}
\end{equation}
Here $\tau_+(1.8)\simeq1.11385\times10^{-7}$, the lower-tail weight below $-4$ is $4.84621\times10^{-33}$, and the two correction terms sum to $1.61771\times10^{-8}$. The relative $L^2$ error is about $3.57158\times10^{-4}$, while $f_c(0)=1$ and $f_c'(0)=2i$ hold exactly.

\FloatBarrier
\section{Relation with weak values}
\label{sec:weak-values}
Like the pointwise local frequency used in the standard superoscillation criterion, the masked mean frequency is directly related to weak values~\cite{aharonov_weak_1988,berry_five_2013}. Introduce the normalized state $\langle x|\psi\rangle=f(x)/\sqrt{N}$ and the self-adjoint spatial-frequency operator $\hat\omega=-i\,d/dx$, with domain $H^1(\mathbb R)$. The corresponding momentum operator is $\hbar\hat\omega$. For position postselection at a point where $f(x)\ne0$, the usual complex weak value is
\begin{equation}
    \omega_{\mathrm w}(x)
    =\frac{\langle x|\hat\omega|\psi\rangle}{\langle x|\psi\rangle}
    =-i\frac{f'(x)}{f(x)},
    \qquad
    \operatorname{Re}\omega_{\mathrm w}(x)=\omega_{\mathrm{loc}}(x).
    \label{eq:point-weak-value}
\end{equation}
These expressions hold almost everywhere under the stated regularity assumptions. Thus it is the real part of the weak value that measures the local phase gradient~\cite{berry_five_2013}.

To describe postselection by transmission through the mask, let $\hat K_m=m(\hat x)$ be the amplitude-transmission operator. Accepting transmission through the mask, without resolving the transmitted position, corresponds to the positive measurement effect
\begin{equation}
    \hat E_m=\hat K_m^\dagger\hat K_m
    =m^2(\hat x)
    =\int_{-\infty}^{+\infty}m^2(x)|x\rangle\langle x|\,dx,
    \qquad
    \langle\psi|\hat E_m|\psi\rangle=W.
    \label{eq:mask-effect}
\end{equation}
Since $0\leq\hat E_m\leq\hat I$, the pair $\{\hat E_m,\hat I-\hat E_m\}$ defines a valid two-outcome positive operator-valued measure (POVM). A smooth amplitude mask generally corresponds to a non-projective POVM effect, whereas an ideal binary spatial window corresponds to an orthogonal projector. An ideal binary window, however, need not be an admissible mask in the sense of Sec.~\ref{sec:criterion}, since it may introduce discontinuities in the transmitted wavefunction. The generalized complex weak value conditioned on mask transmission is~\cite{dressel_imaginary_2012,kofman_nonperturbative_2012}
\begin{equation}
    \omega_{\mathrm w}[m]
    =\frac{\langle\psi|\hat E_m\hat\omega|\psi\rangle}
    {\langle\psi|\hat E_m|\psi\rangle}
    =\frac{-i}{NW}\int_{-\infty}^{+\infty}m^2(x) f(x)^*f'(x)\,dx.
    \label{eq:mask-weak-value}
\end{equation}
Taking the real part yields
\begin{equation}
    \boxed{\operatorname{Re}\omega_{\mathrm w}[m]
    =\frac{1}{NW}\int m^2(x)\operatorname{Im}[f(x)^*f'(x)]\,dx
    =\langle\omega\rangle_m.}
    \label{eq:masked-mean-weak-value}
\end{equation}
For states satisfying the regularity assumptions of Sec.~\ref{sec:criterion}, the same equality follows from the operator identity
\begin{equation}
    \begin{gathered}
    \frac{\hat E_m\hat\omega+\hat\omega\hat E_m}{2}
    =\hat K_m\hat\omega\hat K_m,\\
    \operatorname{Re}\omega_{\mathrm w}[m]
    =\langle\psi_m|\hat\omega|\psi_m\rangle,
    \qquad
    |\psi_m\rangle=\frac{\hat K_m|\psi\rangle}{\sqrt W}.
    \end{gathered}
    \label{eq:mask-symmetric-identity}
\end{equation}

Operationally, one may weakly measure $\hat\omega$ before the mask and retain only transmitted events. For a standard von Neumann measurement with an initially real Gaussian pointer wavefunction, the pointer's conditional mean position shift, divided by the coupling strength, tends to $\langle\omega\rangle_m$ in the weak-coupling limit, while the transmission probability tends to $W$~\cite{dressel_imaginary_2012}. For an admissible mask, an ordinary frequency measurement on the transmitted state also gives $\langle\omega\rangle_m$ as its mean. If a family of masks shrinks around $x_0$, where $f$ is continuously differentiable and nonzero, $\omega_{\mathrm w}[m]$ tends to the pointwise weak value~\eqref{eq:point-weak-value}.

\FloatBarrier
\ack{I am grateful to Michael Berry for very valuable feedback on this work and, in particular, for suggesting some of the examples and applications used to assess the usefulness of the proposed definition. I thank Filippo Cardano and Francesco Di Colandrea for reading the manuscript and providing useful feedback.}

\section*{AI disclosure statement}
I used ChatGPT 6 Astra/Sol (OpenAI) to refine the mathematical arguments, develop the illustrative examples and proofs, and edit the English. I conceived the definition of $W$-superoscillations, selected the examples, independently verified all results, derivations, and conclusions and take full responsibility for the manuscript.

\bibliographystyle{iopart-num}
\bibliography{Wsuperoscillations}

\providecommand{\newblock}{}
\begin{thebibliography}{10}
\expandafter\ifx\csname url\endcsname\relax
  \def\url#1{{\tt #1}}\fi
\expandafter\ifx\csname urlprefix\endcsname\relax\def\urlprefix{URL }\fi
\providecommand{\eprint}[2][]{\url{#2}}
% Bibliography created with iopart-num v2.1
% /biblio/bibtex/contrib/iopart-num

\bibitem{berry_faster_1994}
Berry M 1994 Faster than {Fourier} {\em Quantum {Coherence} and {Reality}: {In}
  {Celebration} of the 60th {Birthday} of {Yakir} {Aharonov}\/} ed Anandan J~S
  and Safko J~L (Singapore: World Scientific) pp 55--65

\bibitem{kempf_black_2000}
Kempf A 2000 {\em Journal of Mathematical Physics\/} {\bf 41} 2360--2374

\bibitem{aharonov_soft_1991}
Aharonov Y, Popescu S and Rohrlich D 1991 How a soft photon can emit a hard
  photon preprint TAUP 1847-90, Tel Aviv University, Tel Aviv, Israel

\bibitem{berry_evolution_2006}
Berry M~V and Popescu S 2006 {\em Journal of Physics A: Mathematical and
  General\/} {\bf 39} 6965--6977

\bibitem{ferreira_nyquist_2006}
Ferreira P~J~S~G and Kempf A 2006 {\em IEEE Transactions on Signal
  Processing\/} {\bf 54} 3732--3740

\bibitem{berry_roadmap_2019}
Berry M, Zheludev N, Aharonov Y, Colombo F, Sabadini I, Struppa D~C, Tollaksen
  J, Rogers E~T~F, Qin F, Hong M, Luo X, Remez R, Arie A, Götte J~B, Dennis
  M~R, Wong A~M~H, Eleftheriades G~V, Eliezer Y, Bahabad A, Chen G, Wen Z,
  Liang G, Hao C, Qiu C~W, Kempf A, Katzav E and Schwartz M 2019 {\em Journal
  of Optics\/} {\bf 21} 053002 ISSN 2040-8978 2040-8986

\bibitem{chen_superoscillation_2019}
Chen G, Wen Z~Q and Qiu C~W 2019 {\em Light: Science \& Applications\/} {\bf 8}
  56 ISSN 2047-7538

\bibitem{zheludev_optical_2022}
Zheludev N~I and Yuan G 2022 {\em Nature Reviews Physics\/} {\bf 4} 16--32 ISSN
  2522-5820

\bibitem{jordan_superoscillations_2025}
Jordan A~N, Howell J~C, Vamivakas N and Karimi E 2025 Superoscillations and
  {Physical} {Applications} {\em Operator {Theory}\/} (Springer, Basel) pp
  1--33 arXiv:2505.22925 [quant-ph]

\bibitem{huang_optical_2007}
Huang F~M, Chen Y, Garc\'ia~de Abajo F~J and Zheludev N~I 2007 {\em Journal of
  Optics A: Pure and Applied Optics\/} {\bf 9} S285--S288

\bibitem{rogers_lens_2012}
Rogers E~T~F, Lindberg J, Roy T, Savo S, Chad J~E, Dennis M~R and Zheludev N~I
  2012 {\em Nature Materials\/} {\bf 11} 432--435

\bibitem{yuan_quantum_2016}
Yuan G~H, Vezzoli S, Altuzarra C, Rogers E~T, Couteau C, Soci C and Zheludev
  N~I 2016 {\em Light: Science \& Applications\/} {\bf 5} e16127 ISSN 2047-7538

\bibitem{ghosh_azimuthal_2023}
Ghosh B, Daniel A, Gorzkowski B and Lapkiewicz R 2023 {\em Optica\/} {\bf 10}
  1217--1222 ISSN 2334-2536

\bibitem{ma_observation_2026}
Ma X, Zhang H, Wei W, Tai Y, Qian Y, Li X and Shen Y 2026 {\em Advanced
  Photonics\/} {\bf 8} 026008 ISSN 2577-5421

\bibitem{berry_superoscillations_2019}
Berry M~V 2019 {\em Journal of Physics A: Mathematical and Theoretical\/} {\bf
  52} 015202 ISSN 1751-8113 1751-8121

\bibitem{berry_semiclassical_2021}
Berry M~V and Shukla P 2021 {\em New Journal of Physics\/} {\bf 23} 113014 ISSN
  1367-2630

\bibitem{cameron_evidence_2026}
Cameron P, Di~Colandrea F, Cardano F and Marrucci L 2026 Evidence for
  counterfactual violation of local conservation laws in quantum events
  arXiv:2608.09205 [quant-ph]

\bibitem{berry_uncertainty_2022}
Berry M~V and Shukla P 2022 {\em Journal of Physics A: Mathematical and
  Theoretical\/} {\bf 55} 224003

\bibitem{berry_escaping_2018}
Berry M~V and Fishman S 2018 {\em Journal of Physics A: Mathematical and
  Theoretical\/} {\bf 51} 025205 ISSN 1751-8113 1751-8121

\bibitem{berry_superoscillations_2020}
Berry M~V 2020 {\em Journal of Physics A: Mathematical and Theoretical\/} {\bf
  53} 225201 ISSN 1751-8113, 1751-8121

\bibitem{li_proposal_2024}
Li Y, Polo-Gómez J and Martín-Martínez E 2024 {\em Journal of Physics A:
  Mathematical and Theoretical\/} {\bf 57} 135202 ISSN 1751-8113, 1751-8121

\bibitem{lee_prescribed_2014}
Lee D~G and Ferreira P~J~S~G 2014 {\em IEEE Transactions on Signal
  Processing\/} {\bf 62} 3371--3378

\bibitem{aharonov_weak_1988}
Aharonov Y, Albert D~Z and Vaidman L 1988 {\em Physical Review Letters\/} {\bf
  60} 1351--1354

\bibitem{berry_five_2013}
Berry M~V 2013 {\em European Journal of Physics\/} {\bf 34} 1337--1348 ISSN
  0143-0807 1361-6404

\bibitem{dressel_imaginary_2012}
Dressel J and Jordan A~N 2012 {\em Physical Review A\/} {\bf 85} 012107

\bibitem{kofman_nonperturbative_2012}
Kofman A~G, Ashhab S and Nori F 2012 {\em Physics Reports\/} {\bf 520} 43--133

\end{thebibliography}
\end{document}